\documentclass[apj]{emulateapj}

\usepackage{color}
\usepackage{CJKutf8}
\usepackage{subfigure}
\usepackage[colorlinks=true,citecolor=blue,linkcolor=blue]{hyperref}
\usepackage{amsmath}

\usepackage{lineno}
\expandafter\def\csname 0509 \endcsname{SNR 0509$-$67.5}
\expandafter\def\csname 0519 \endcsname{SNR 0519$-$69.0}
\expandafter\def\csname n103b \endcsname{N103B}
\expandafter\def\csname deml71 \endcsname{DEM L71}
\expandafter\def\csname 0548 \endcsname{SNR 0548$-$70.4}
\expandafter\def\csname 0509_ \endcsname{0509$-$67.5}
\expandafter\def\csname 0519_ \endcsname{0519$-$69.0}
\expandafter\def\csname 0548_ \endcsname{0548$-$70.4}
\newcommand {\snr}[1]{\csname #1 \endcsname}
\newcommand {\msun}{$M_\odot$}

\newcommand {\ha}{H$\alpha$\ }

\begin{document}
\begin{CJK}{UTF8}{bsmi}

\title{SNR 0548--70.4: Mixture-Model Assessment of the Explosion Center\\ and Implications for the Progenitor System}


\author{Chuan-Jui Li (李傳睿)\altaffilmark{* 1}, Wing-Ying Eaudrie Wan (尹穎盈)\altaffilmark{1}, Yu-Kai Lin (林昱愷)\altaffilmark{1}, \\ Kuo-Chuan Pan (潘國全)\altaffilmark{2}}
 
\affil{$^1$ Graduate Institute of Applied Physics, National Chengchi University, Taipei 116026, Taiwan\ 
\\*cjli@nccu.edu.tw\\
$^2$ Department of Physics and Institute of Astronomy, National Tsing Hua University, Hsinchu 30013, Taiwan
}

\altaffiltext{1}{Corresponding author: Chuan-Jui Li}
%

\begin{abstract}
We develop a mixture-model framework to assess the explosion center of a supernova remnant (SNR) and quantify its positional uncertainty. Within this framework, Gaussian mixture model fitting performs an unsupervised machine-learning-based decomposition of the observed H$\alpha$ brightness distributions into multiple Gaussian components. From the fitted components, we identify the Balmer-dominated shock fronts that define the outer shell.  We apply this approach to SNR\,0548--70.4 and derive a revised SN explosion site.
Using the revised explosion center, we conduct a refined search for surviving companions of the SN Ia progenitor. Because SNR\,0548--70.4 is relatively old and contains many candidate stars, we consider the explosion-center uncertainty at the 68.27\%, 95.45\%, and 99.73\% enclosed-probability levels to progressively constrain the candidates.  We find no particularly convincing main-sequence companion candidate,
although such a companion cannot be fully excluded. In the color--magnitude diagrams, one candidate lies close to the position of a main-sequence
model at an age of several thousand years, but lies near the outer boundary of the primary search region at the 95.45\% level, making it a less favored candidate. We also compare the candidates with symbiotic-channel models for SN Ia progenitors. Several stars overlap with the symbiotic-channel predictions in the CMDs, suggesting that a symbiotic-channel origin remains possible for SNR\,0548--70.4. Further observations are required to constrain the nature of the candidates. In addition, we estimate an upper limit to the detected ionized circumstellar medium mass of $0.18$--$0.38\,M_\odot$, assuming a filling factor of unity.
\end{abstract}


\section{Introduction}  \label{sec:introduction}

Type Ia supernovae (SNe Ia) play a fundamental role in modern astrophysics. Their use as standardizable candles led to the discovery of the accelerating expansion of the Universe \citep{Riess1998, Perlmutter1999} and hence to the inference of dark energy \citep{Frieman2008}. They are also major producers of iron-group elements and important contributors to the chemical enrichment of the interstellar medium. Despite their importance, however, the nature of their progenitor systems and the physical pathways leading to their explosions remain uncertain (see \citealt{Ruiter2025} for a review).

SNe Ia are generally understood to result from the thermonuclear explosions of carbon--oxygen white dwarfs (WDs) in binary systems. Two classical progenitor scenarios are generally considered: the single-degenerate (SD) scenario, in which a WD accretes material from a non-degenerate companion \citep{Whelan1973, Nomoto1982}, and the double-degenerate (DD) scenario, involving two WDs \citep{Iben1984, Webbink1984}. In the SD scenario, the companion can be a main-sequence (MS) star \citep{Ivanova2004, Wang2010}, a helium star \citep{Bildsten2007, Wang2009b}, a subgiant \citep{Podsiadlowski2003}, a red giant (RG; \citealt{Hachisu1999, Hachisu2008}), or an asymptotic giant branch (AGB) star \citep{Chiotellis2012, Burkey2013}. Recent studies have further explored systems with lower-mass companions, including M stars \citep{Wheeler2012, RuizLapuente2023, Pan2026}. In DD systems, the explosion may result from the merger or interaction of two WDs \citep{Pakmor2010, Kushnir2013}. However, the classical SD and DD scenarios may not fully explain the observed diversity of SNe Ia. Alternative models have been proposed, including spin-up/spin-down systems \citep{DiStefano2011, Justham2011}, core-degenerate systems \citep{Livio2003, Kashi2011}, and the dynamically driven double-degenerate double-detonation (D$^6$) scenario \citep{Shen2018a, Shen2018b}. See \citealt{Wang2012, Maoz2014, Wang2018, Ruiter2025} for reviews.


To differentiate SD and DD scenarios, one of the direct ways is to search for a surviving companion within a Type Ia supernova remnant (SNR Ia, \citealt{RuizLapuente1997, Canal2001}). In the classical SD scenario, the non-degenerate companion can survive the SN explosion \citep{Marietta2000, Pan2014, Wang2025, Pan2026}. After the interaction with the SN ejecta, the surviving companion may show observable signatures, including unusual photometric properties \citep{Marietta2000, Pan2010, Pan2012a, Pan2012b, Pan2013, Pan2014, Wang2025, Pan2026}, peculiar kinematics, rapid rotation, or chemical contamination \citep{RuizLapuente2004, Gonzalez2009, Gonzalez2012, Kerzendorf2013}. In contrast, the conventional DD merger scenario leaves no non-degenerate surviving companion. Therefore, identifying a surviving companion within an SNR Ia can provide direct evidence for a progenitor system containing a non-degenerate star \citep{RuizLapuente1997, Canal2001}, while a non-detection can place constraints on the SD scenario \citep{RuizLapuente2004, Schaefer2012, Edwards2012, Kerzendorf2012, Kerzendorf2013, Pagnotta2015, Litke2017, Kerzendorf2018b, RuizLapuente2018b, RuizLapuente2023, Pan2026}. A non-detection may point to SD systems with a low-mass companion, a small
binary separation, or a non-standard SD model \citep{Pan2014, Rau2022}. See \citealt{RuizLapuente2019review} for a review of theory and observations of surviving companions of SNe Ia. The detection of dense circumstellar medium (CSM) can also provide additional evidence for an SD origin \citep{Hachisu2008}. 

To search for a surviving companion within an SNR Ia, a critical prerequisite is a reliable determination of the SN explosion site. After the SN explosion, a surviving companion would run away from the explosion site at a velocity related to its pre-explosion orbital motion and the post-impact kick velocity \citep{Marietta2000, Pan2014}. Companion candidates are therefore searched for within a region around the explosion position. The size of this region depends on the age of the SNR, the expected runaway velocity of the surviving companion, and the uncertainty of the explosion site. Among these factors, we focus here on the assessment of the explosion site and its positional uncertainty, along with their effects on the search region and the identification of candidate stars.

The geometric center of an SNR is often adopted as an estimate of the
SN explosion site. However, the observed geometry and physical
structures of an SNR are affected by both the SN explosion and its
interaction with the surrounding medium. An SNR can show different
structures at different wavelengths, as seen in Kepler's SNR and N103B
\citep{Blair1991, Williams2014, Li2017, Blair2020, Lin2026}. Therefore,
geometric centers inferred from different wavelength ranges may differ,
and the present-day geometric center does not necessarily coincide
exactly with the SN explosion site. This can lead to different estimates
of the explosion site and thereby affect searches for surviving
companions of SN Ia progenitors \citep{Li2017, Li2019, Lin2026}.


Previous studies have often determined the explosion center primarily using X-ray emission. However, X-ray emission is strongly sensitive to the ambient density and surrounding environment \citep{Ou2018}, so ambient-density gradients can significantly affect the observed X-ray structures. An alternative approach is to determine the explosion center using the Balmer-dominated shocks \citep{Litke2017, Li2017, Li2019, Lin2026, Wan2026}. Balmer-dominated shocks are collisionless shocks propagating into a partially neutral ambient medium \citep{Chevalier1980}. The resulting Balmer-dominated filaments trace the shock front, and their curvature can be used to infer the explosion center. We therefore use the Balmer-dominated shell as an independent probe of the explosion site. In previous studies, the outer Balmer shell of SNRs Ia was approximated by an ellipse, and the fitted ellipse center was adopted as the SN explosion site \citep{Litke2017, Li2017, Li2019}.

This approach has been applied to the five youngest SNRs Ia in the Large Magellanic Cloud (LMC), \snr{0509}, \snr{0519}, \snr{n103b}, \snr{deml71}, and \snr{0548} \citep{Litke2017, Li2017, Li2019, Wan2026}, all of which exhibit Balmer-dominated shocks. Possible surviving companions have been proposed in \snr{0519}, \snr{n103b}, and \snr{deml71} \citep{Li2017, Li2019, Wan2026}, while dense CSM has been detected in \snr{0519}, \snr{n103b}, \snr{deml71}, and \snr{0548} \citep{Li2017, Li2019, Li2021}. Furthermore, the physical properties of CSM in these four LMC SNRs Ia appear to have an evolutionary effect \citep{Li2021}. However, the SN explosion sites and their positional uncertainties for these LMC SNRs Ia were not systematically assessed in previous studies \citep{Litke2017, Li2017, Li2019}. This may affect the definition of the search regions and the identification of surviving-companion candidates.


\begin{figure}[]
    \includegraphics[width=0.5\textwidth]{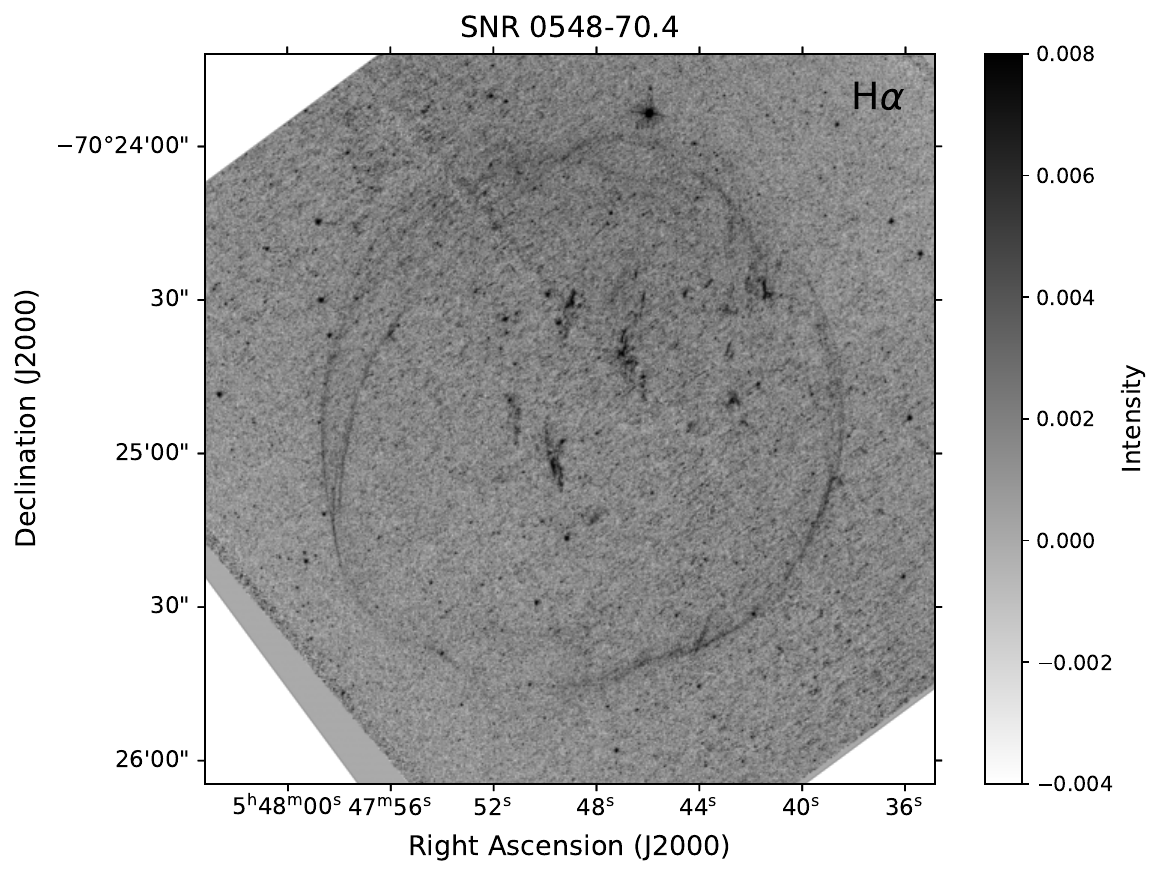}    
    \caption{HST \ha\ images of \snr{0548} with bilinear interpolation. The HST image is shown in units of electrons s$^{-1}$ pixel$^{-1}$.}
    \label{SNR0548_Halpha}
\end{figure}

Among the five youngest LMC SNRs Ia, \snr{0509} exhibits the most regular and nearly circular shape, allowing its geometric center to be more tightly constrained \citep{Schaefer2012, Litke2017, Arunachalam2022}. In contrast, \snr{n103b} shows highly asymmetric structures \citep{Williams2014, Li2017}. In comparison with these two remnants, \snr{0548} represents an intermediate case. Its Balmer-dominated shell is globally fairly regular: more than approximately 75\% of the observed shell periphery could be reasonably described by an elliptical shell \citep{Li2019}, as shown in Figure~\ref{SNR0548_Halpha}. Nevertheless, faint extended structures toward the northwest and southeast deviate from the fitted ellipse, indicating modest departures from a simple regular geometry. Moreover, the \ha shell of \snr{0548} is considerably fainter than those of the other young LMC Ia SNRs. 
The combination of its faint H$\alpha$ shell and moderate deviations from a regular geometry makes \snr{0548} well suited for developing
a framework to assess the explosion center and quantify its
positional uncertainty. 

For \snr{0548}, the importance of assessing the explosion site and its
positional uncertainty can be illustrated quantitatively. At the
distance of the LMC, approximately 50 kpc \citep{Pietrzynski2019}, an
angular distance of $1\arcsec$ corresponds to about 0.24 pc. For
comparison, \snr{0548} has an adopted physical diameter of about 28.1 pc
\citep{Ou2018}, so $1\arcsec$ corresponds to only about 0.9\% of this
scale. Given the estimated age of $\sim$10,000 yr for \snr{0548}
\citep{Hendrick2003}, a $1\arcsec$ offset corresponds to a difference
of about 24 km s$^{-1}$ in the inferred transverse velocity of a
surviving companion of the SN progenitor. Thus, although such an offset
is small relative to the overall size of the remnant, it can still be
important for a surviving companion search. Moreover, among the five youngest LMC SNRs Ia, \snr{0548} is the oldest. A surviving companion therefore has had more time to move away from the explosion site. In \citet{Li2019}, \snr{0548} consequently had the largest surviving-companion search region among these remnants and the largest number of candidate stars within that region. Thus, even an offset of several arcseconds can significantly affect the
selection of surviving-companion candidates. A reliable estimate of both
the explosion site and its positional uncertainty is therefore important
for constraining the SN progenitor system.

In this study, we develop a mixture-model framework to assess the explosion site of an SNR and quantify its positional uncertainty. We apply a Gaussian Mixture Model (GMM; \citealt{McLachlan2000}) to the H$\alpha$ brightness distributions of
\snr{0548} along different position angles. The GMM performs an unsupervised machine-learning-based decomposition of each brightness profile into multiple Gaussian components, allowing the shock-front structures to be more clearly identified. Based on the
identified shock fronts, we define the outer shell boundaries along
each position angle and systematically assess the SN explosion site
and its positional uncertainty. Our goal is not to assign a unique and definitive geometric center to
\snr{0548}. Instead, we aim to develop a general framework that can be
applied to other LMC SNRs Ia with more complex or incomplete shell
structures. We have tested the framework on the five young Type Ia SNRs in the LMC. An application to DEM L71, one of these SNRs, will be presented in \citet{Wan2026}.

Using the revised explosion site of \snr{0548} and its positional
uncertainty, we redefine the search region for a possible surviving
companion of the SN progenitor. We then re-examine the stars within
this region. Because \snr{0548} is relatively old and therefore
contains many candidate stars, we consider three enclosed-probability
levels of the explosion-center uncertainty, 68.27\%, 95.45\%, and
99.73\%, to progressively constrain the surviving-companion
candidates.
In \citet{Li2019}, the candidate stars were compared with post-impact
evolutionary models of surviving MS and helium-star companions
\citep{Pan2014} in the color--magnitude diagrams (CMDs). In this work, we
further incorporate symbiotic-channel models of surviving companions
\citep{Wang2025} to search for possible RG, AGB, thermally pulsing AGB (TP-AGB), and post-He-flash RG companions. In addition, we estimate
the mass of the CSM within \snr{0548} to further constrain the nature
of its SN progenitor system.

This paper is organized as follows. Section 2 describes the observations and data used in this work. Section 3 presents the GMM-based assessment of the explosion center and its positional uncertainty. Section 4 revisits the search for a surviving companion of the SN progenitor and compares the candidates with symbiotic-channel models of surviving companions. Section 5 estimates the CSM mass associated with \snr{0548}. Section 6 presents the discussion and summary.

\section{Observations} \label{sec:observations}  


We use \textit{Hubble Space Telescope} (HST) images of \snr{0548} taken with the UVIS channel of Wide Field Camera 3 (WFC3) in Program 13282 (PI: Chu). The observations were obtained with the F475W, F555W, F814W, and F656N (H$\alpha$) filters. The continuum-band images are used to study the stellar population and search for possible surviving companions of the SN progenitor, while the H$\alpha$ image is used to trace the Balmer-dominated shocks and assess the SN explosion site and its positional uncertainty.

The UVIS channel of WFC3 has a $162\arcsec \times 162\arcsec$ field of view (FOV) and a pixel scale of $0\farcs04$ pixel$^{-1}$. At the distance of the LMC, approximately 50 kpc, this corresponds to about 0.01 pc pixel$^{-1}$. The observations were dithered using the WFC3-UVIS-GAP-LINE pattern with three points and a point spacing of $2\farcs414$. The minimum total exposure time of each observation was 1050 s. To mitigate charge transfer efficiency (CTE) effects in WFC3, FLASH values of 5, 11, and 4 were adopted for the F475W, F656N, and F814W observations, respectively.

To examine the stellar population within and around \snr{0548}, we use the stellar photometry obtained with DOLPHOT, which is adapted from HSTPHOT with HST-specific modules \citep{Dolphin2000}. Following \citet{Li2019}, stars are selected using the photometric criteria of signal-to-noise ratio (S/N) $>5$, $\mathrm{sharp}^2 < 0.1$, and crowd $<1.0$ to remove nonstellar or poorly measured sources. The photometry is calibrated in the Vega magnitude system. We use the resulting F475W, F555W, and F814W photometry to construct CMDs for the surviving-companion search. 

\section{\bf Explosion Center Assessment} \label{sec:center}

In this study, we develop a mixture-model framework to assess
the explosion center and its positional uncertainty through a systematic
characterization of the geometric structures of an SNR. The method uses GMM fitting \citep{McLachlan2000} to perform an unsupervised machine-learning-based decomposition of the observed emission into individual Gaussian components. The fitted components are then examined to identify the structures associated with the SN shock front.  These shock structures are then used to define the SNR boundary and assess the explosion center and its positional uncertainty. The framework is designed to retain the local structures of the remnant and can therefore be applied to SNRs that cannot be adequately described by a single circular or elliptical model.

The assessment of the explosion center depends on how the SNR boundary
is defined. However, the observed structures of an SNR can be affected by both the SN explosion and its interaction with the surrounding environment. Therefore, fitting a single overall geometric shape to the entire remnant may work well for a highly regular SNR but becomes increasingly difficult as the shell becomes asymmetric, incomplete, or contaminated by interior emission. Similarly, applying a single image-recognition criterion to the entire remnant may not distinguish the physical structures that trace the forward shock from unrelated emission. A reliable assessment of the explosion center therefore
requires the shock structures that define the SNR boundary to be clearly
identified.

In some young SNRs Ia, collisionless shocks propagating into a partially neutral ambient medium produce Balmer-dominated filaments \citep{Chevalier1980} that trace the forward shock. The locations and curvature of these filaments can therefore be used to assess the SN explosion center \citep{Litke2017, Li2017, Li2019, Wan2026, Lin2026}. We therefore use the HST H$\alpha$ image to identify the Balmer-dominated shock structures and define the outer boundary of the remnant. Instead of fitting the entire Balmer shell of the remnant with a single global shape, our approach analyzes these shock structures locally at different position angles. The emission along each direction is decomposed independently, allowing the shock-front structures to be clearly identified.

Among the five youngest LMC SNRs Ia, \snr{0548} provides a useful case for developing this framework. 
It has been classified as a Type Ia
remnant based on its X-ray ejecta abundances \citep{Hendrick2003}.
Its Balmer-dominated shell is globally fairly regular, with approximately 75\% of the outer shell reasonably described by an ellipse \citep{Li2019}, but it also shows modest deviations from this simple geometry. In addition, its Balmer-dominated
shell is substantially fainter than those of other young LMC SNRs Ia,
and its environment has also been imaged by DeMCELS \citep{Points2024}.
For comparison, \snr{0509} has a bright, well-defined, and nearly
circular Balmer-dominated shell, allowing its geometric center to be
tightly constrained \citep{Schaefer2012, Litke2017, Arunachalam2022}.
In contrast, N103B shows a substantially more asymmetric and incomplete
shell \citep{Williams2014, Li2017, Blair2020}.
These comparisons place \snr{0548} between highly regular SNRs and
those with more complex or incomplete structures, providing an
intermediate case for extending the framework to the latter.
We therefore present the first application to \snr{0548}, while the same framework will subsequently be applied to other young LMC SNRs Ia. An application to \snr{deml71}, together with an updated surviving-companion search, will be presented in \citet{Wan2026}.

\subsection{Explosion Center Assessment Procedure} \label{sub:procedure}

We outline the procedure used to assess the explosion center of
\snr{0548} using the HST H$\alpha$ image. The same basic
procedure can be adapted to other SNRs, while parameters such as the
size of the rectangular aperture, the fitting range for the selected
shell region, the angular step between successive position
angles, and the maximum number of
Gaussian components can be adjusted according to the structure and
S/N of each remnant.

\begin{figure*}[]
    \includegraphics[width=0.5\textwidth]{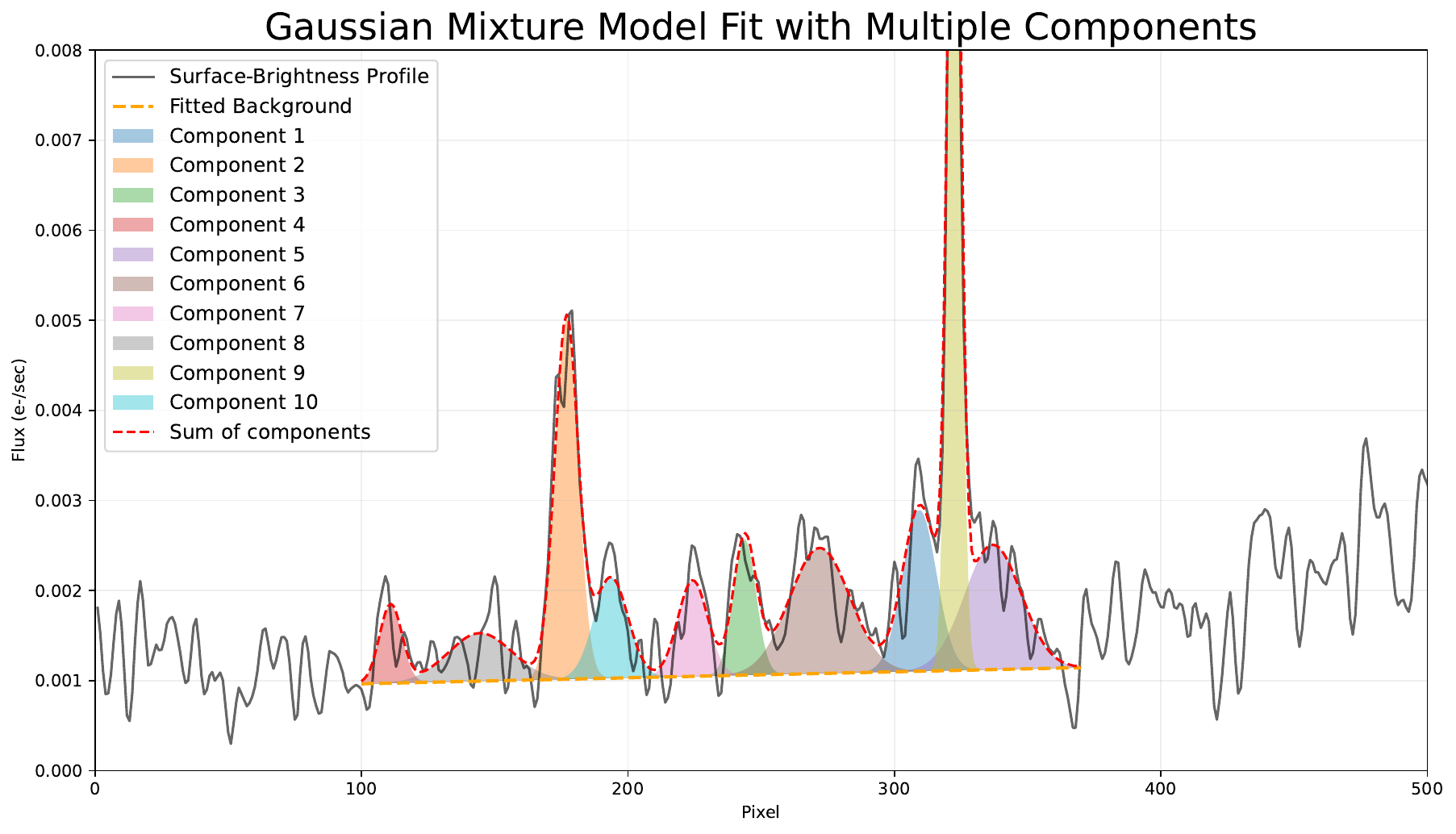}
    \includegraphics[width=0.5\textwidth]{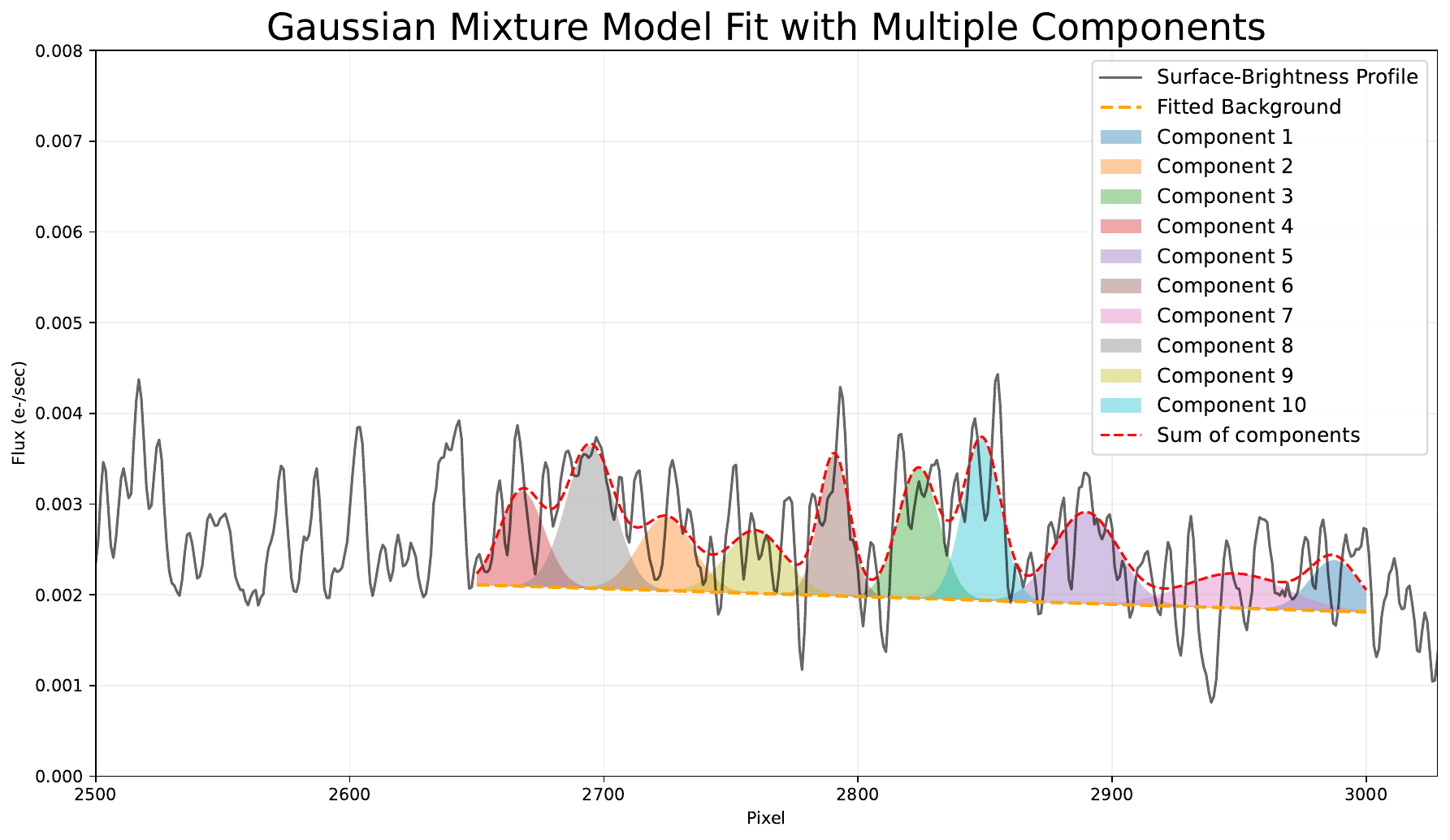}
    \caption{HST \ha surface-brightness profiles extracted with a
$2\arcsec$-wide rectangular aperture, together with the GMM fits.
Left: A high-S/N example at a position angle of $220^\circ$. The second
fitted Gaussian component (orange) represents the shock front, while the
ninth component, which is brighter than the shock front, is associated
with a star. Right: A low-S/N example at a position angle of
$90^\circ$. The tenth fitted Gaussian component (cyan) represents the
shock front, illustrating that the shock front can still be identified
in a relatively low-S/N profile.}
    \label{0548fit}
\end{figure*}

\begin{figure*}[]
\includegraphics[width=0.5\textwidth]{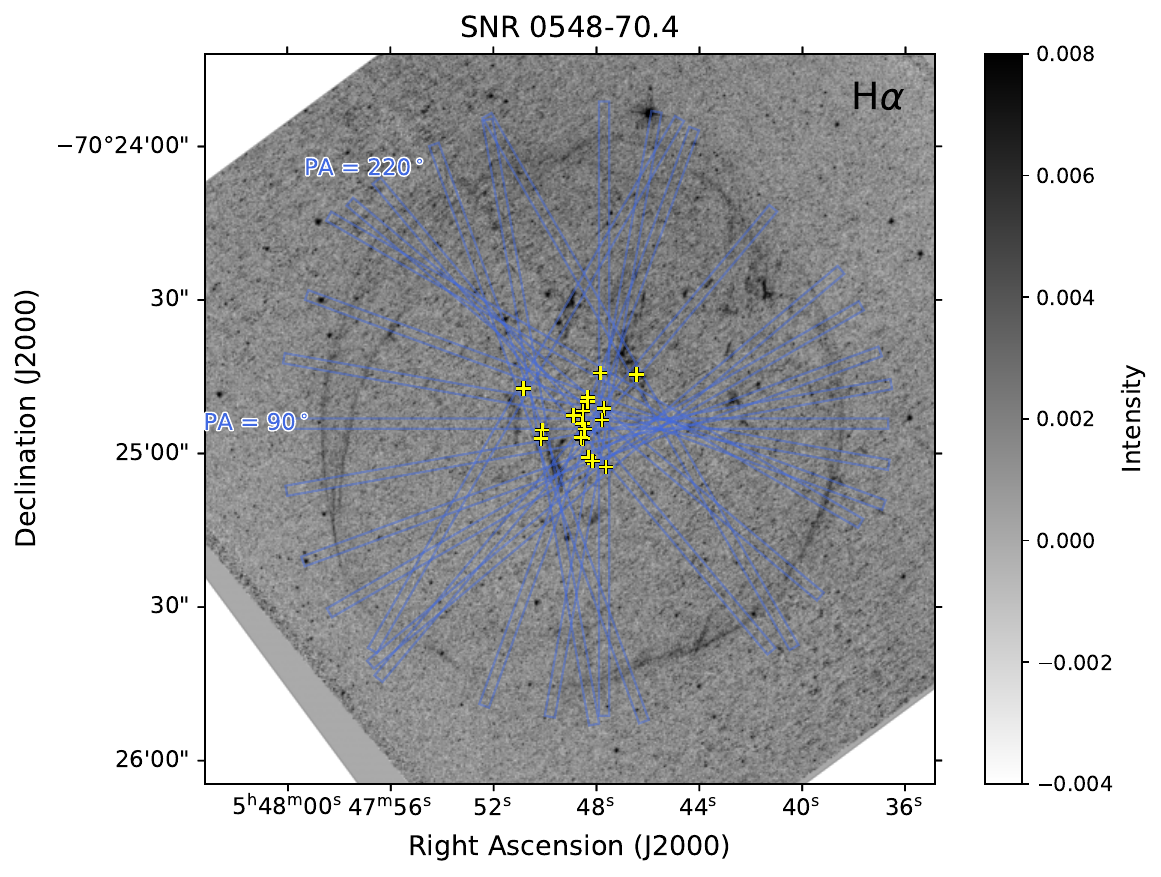}
\includegraphics[width=0.5\textwidth]{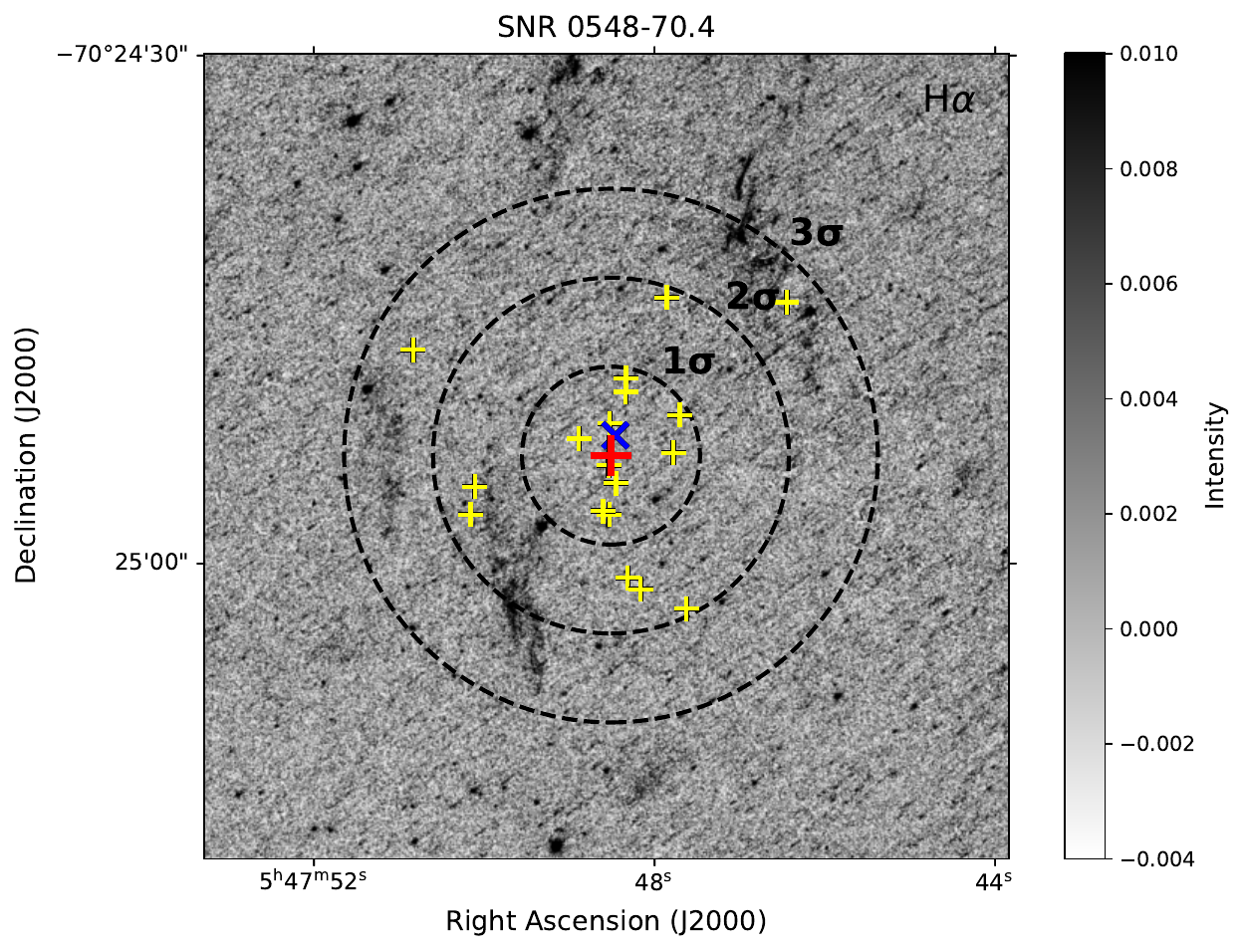}
    \caption{ Left: The $2\arcsec$-wide rectangular apertures used at the 18 position angles are shown in light blue. At each position angle, the aperture is shifted across the remnant to locate the position where the detectable H$\alpha$ emission covers the largest extent. The yellow crosses mark the midpoint positions of pairs of opposite SNR boundaries derived at the 18 position angles. 
Right: A region near the center of \snr{0548}, with an angular size of approximately $48\arcsec \times 48\arcsec$. The explosion center of \snr{0548} and its positional uncertainties, 
derived from the midpoint positions of pairs of opposite SNR boundaries. 
The yellow crosses mark the midpoint positions derived at 18 position angles, 
and the red cross marks their mean position at R.A. 
= 5:47:48.5097 and decl. = -70:24:53.604 (J2000), which 
is adopted as the explosion center. The blue X marks the explosion center
adopted by \citet{Li2019}. The black dashed circles 
indicate the $1\sigma$, $2\sigma$, and $3\sigma$ positional uncertainties 
of the explosion center, with $1\sigma=5\farcs3$. Here, $\sigma$ denotes the circularized scatter of the 18 midpoint positions, representing the scatter associated with the Balmer-shell geometry.}
    \label{fig:SNR0548_Halpha_centers}
\end{figure*}

\begin{enumerate}

  \item A $2\arcsec$-wide rectangular aperture is placed across the
    entire SNR, initially along the north--south direction. The aperture
    is shifted across the remnant to identify the position where the
detectable H$\alpha$ emission, defined as S/N $>3$, spans the largest extent. 

    \item The H$\alpha$ emission within the aperture is collapsed along
    its width to obtain a one-dimensional surface-brightness profile
    across the SNR.


    \item Two regions containing the shell emission on opposite
    sides of the SNR are selected. The local background emission is
    modeled and subtracted before the GMM analysis.

    \item The H$\alpha$ brightness distribution in each region is
    decomposed into multiple Gaussian components using a one-dimensional
    GMM. For \snr{0548}, we allow up to 10 Gaussian components in the fit
    (Figure~\ref{0548fit}). The preferred number of components is
    determined as described in Section~\ref{sec:gmm}.

    \item The fitted Gaussian components are examined using their mean positions, widths, and amplitudes, together with the corresponding
    structures in the HST image. Components associated with
    interior emission, nebular knots, or stellar objects are excluded.

    \item The Gaussian component associated with the Balmer-dominated shock
    front is identified on each side of the remnant
    (Figure~\ref{0548fit}). The selected shock-front component generally
    corresponds to a prominent outer filament. However, the brightest or
    outermost component can sometimes be associated with other emission.
    A fainter or more interior component is selected as a shock structure
    only when it has a sufficiently high S/N and is
    clearly distinguished from other emission and the background.
    

    \item The mean positions of the two selected shock components
    define the two opposite boundaries of the SNR along that position
    angle. Their midpoint provides one estimate of the explosion center
    along this direction. 

    \item The rectangular aperture is rotated in steps of $10^\circ$, and the
    procedure is repeated over $180^\circ$ for successive position angles. 
    This gives 18 
    pairs of opposite shock boundaries and therefore 18 midpoint positions (Figure~\ref{fig:SNR0548_Halpha_centers}).

    \item The distribution of these midpoint positions is used to assess
    the explosion center of this remnant and its positional uncertainty (Figure~\ref{fig:SNR0548_Halpha_centers}), as
    described in Section~\ref{sub:center}.
  
  
\end{enumerate}

In this study, we adopt an aperture width of $2\arcsec$ to balance the S/N of the shell emission and the spatial definition of the shock front. A wider aperture includes more H$\alpha$ emission and therefore improves the S/N. However, because the emission within the aperture is collapsed along its width to construct a one-dimensional surface-brightness profile, an aperture that is too wide can cause emission from different parts of a filament that is not well aligned with the aperture to span a broader range in the collapsed profile, making the shock-front position less well defined. For \snr{0548}, a width of $2\arcsec$ provides sufficient S/N for the selected shock structures while keeping the shock front well defined. For other SNRs, the aperture width can be adjusted according to the S/N and the local geometry of the shell.

\subsection{Gaussian Mixture Model Fitting} \label{sec:gmm}



For each selected shell region, the H$\alpha$ surface-brightness profile
is analyzed using a one-dimensional GMM. Before GMM fitting, the observed
profile is processed to construct an intensity-weighted probability
distribution. The local background is subtracted, and negative values
are set to zero. The background-subtracted profile is then interpolated
onto a finer spatial grid. If the resulting H$\alpha$ intensities at
positions $s_j$ along the interpolated profile are denoted by $I_j$, the
normalized probability associated with each position is
\begin{equation}
P_j =
\frac{I_j}
{\displaystyle\sum_{j=1}^{M} I_j},
\end{equation}
where $M$ is the number of positions in the interpolated profile and
$\sum_j P_j=1$. Positions are then randomly sampled according to
this probability distribution. With this sampling scheme, brighter locations with stronger H$\alpha$
emission are therefore sampled more frequently than fainter locations with
weaker emission. 
The same number of sampled positions ($N_{\rm samp}=40,000$) is adopted for each selected shell region.

The input to the GMM is thus not the H$\alpha$
surface brightness itself, but a set of positions,
$\{s_i\}$, sampled according to the intensity-weighted 
probability distribution.
This transformation allows different emission features in the surface-brightness
profile to be represented by separate Gaussian components. 
The sampled positions are then modeled using
a one-dimensional GMM \citep{McLachlan2000},
\begin{equation}
p(s)
=
\sum_{k=1}^{K}
\pi_k
\mathcal{N}
\left(
s \mid \mu_k,\sigma_k^2
\right),
\label{eq:gmm}
\end{equation}
where $s$ denotes the position along the one-dimensional profile and $K$ is the number of Gaussian components. The parameter
$\pi_k$ is the mixing coefficient (or mixture weight), 
which represents the relative
contribution of the $k$th component, while $\mu_k$ and $\sigma_k$
represent its mean position and standard deviation,
respectively. For a Gaussian component, $\mu_k$ also corresponds to
its peak position and is used to locate the corresponding emission
structure along the profile.  The mixing coefficients satisfy
\begin{equation}
\pi_k \geq 0,
\qquad
\sum_{k=1}^{K}\pi_k = 1.
\end{equation}
The Gaussian probability density is
\begin{equation}
\mathcal{N}
\left(
s \mid \mu_k,\sigma_k^2
\right)
=
\frac{1}{\sqrt{2\pi\sigma_k^2}}
\exp
\left[
-\frac{(s-\mu_k)^2}{2\sigma_k^2}
\right].
\label{eq:gaussian}
\end{equation}

For each fitted Gaussian component, its peak amplitude in the 
GMM can be derived from the fitted mixing coefficient and standard
deviation as
\begin{equation}
A_k =
\frac{\pi_k}{\sqrt{2\pi}\sigma_k}.
\label{eq:amplitude}
\end{equation}
The amplitude $A_k$ represents the peak height of the $k$th Gaussian
component. It is used to compare
the relative prominence of different fitted components and should not be
interpreted directly as the physical H$\alpha$ flux. A feature with
stronger integrated H$\alpha$ emission generally has a larger mixture
weight, while a spatially narrow H$\alpha$ filament has a smaller
$\sigma_k$. Together, these two parameters determine the amplitude
$A_k$. For visualization, each fitted Gaussian component is rescaled by the
total background-subtracted H$\alpha$ intensity of the profile so that
the GMM can be directly compared with the observed HST
H$\alpha$ profile (electrons s$^{-1}$), as shown in Figure \ref{0548fit}.

For the $N_{\rm samp}$ sampled positions, the GMM parameters are
determined by maximizing the likelihood
\begin{equation}
\mathcal{L}
=
\prod_{i=1}^{N_{\rm samp}}
\left[
\sum_{k=1}^{K}
\pi_k
\mathcal{N}
\left(
s_i \mid \mu_k,\sigma_k^2
\right)
\right],
\end{equation}
or equivalently the log-likelihood,
\begin{equation}
\ln \mathcal{L}
=
\sum_{i=1}^{N_{\rm samp}}
\ln
\left[
\sum_{k=1}^{K}
\pi_k
\mathcal{N}
\left(
s_i \mid \mu_k,\sigma_k^2
\right)
\right].
\label{eq:gmm_likelihood}
\end{equation}
For a given number of components, $K$, a larger maximum likelihood indicates that the model provides a better
description of the sampled distribution. We perform the fitting
using the expectation--maximization (EM) algorithm implemented in the
\texttt{GaussianMixture} class of \texttt{scikit-learn}. The EM
algorithm iteratively estimates the probability that each sampled
position belongs to each Gaussian component and then updates the
component means, variances, and mixing coefficients. The iterations continue until convergence is reached.

For each selected shell region, we fit GMMs with $K=1$--10 Gaussian components.
Increasing $K$ generally increases the maximum likelihood because more
components provide greater flexibility. However, adding too many
components can cause the model to reproduce small-scale fluctuations
or noise rather than physically meaningful structures. We therefore
select the preferred value of $K$ using the Bayesian information
criterion (BIC),
\begin{equation}
\mathrm{BIC}
=
k_{\mathrm{par}}\ln N_{\rm samp}
-
2\ln\hat{\mathcal{L}},
\label{eq:bic}
\end{equation}
where $\hat{\mathcal{L}}$ is the maximum likelihood obtained from the best-fitting GMM parameters and
$k_{\mathrm{par}}$ is the number of free parameters in the model. For
a one-dimensional GMM with $K$ components, there are $K$ means,
$K$ variances, and $K-1$ independent mixing coefficients because the
mixing coefficients must sum to unity, giving
\begin{equation}
k_{\mathrm{par}} = 3K-1.
\end{equation}
The same value of $N_{\rm samp}=40,000$ is used for all selected shell regions to keep the sampling procedure consistent across position angles. 

The first term in Equation~(\ref{eq:bic}) penalizes increasingly
complex models, whereas the second term favors models that provide a
better fit to the sampled distribution. The BIC therefore balances
goodness of fit against model complexity. A model with too few
components may merge physically distinct emission structures into a
single broad component, whereas a model with too many components may
divide one emission feature into several unnecessary
components. The model with the lowest BIC is adopted as the preferred
description of the H$\alpha$ profile for each selected shell region.

The preferred GMM therefore decomposes the sampled position distribution derived from the H$\alpha$ surface-brightness profile into $K$ distinct Gaussian components. These components do not initially carry a physical classification. They may correspond to diffuse interior emission, Balmer-dominated filaments, dense nebular knots, stellar objects, or other H$\alpha$-emitting features. Their physical interpretation is determined only after their mean positions, widths, and amplitudes are compared with the associated structures in the HST H$\alpha$ image of \snr{0548}.

Because the fitting is performed independently for each selected shell region at each position angle,
both the preferred number of components, $K$, and the fitted properties of individual components
can vary around the SNR. A profile containing only a simple outer filament
may require only a small number of components, whereas a profile containing
several distinct emission features in addition to the shock front may
require a more complex model. Allowing $K$ to vary across selected shell regions and position angles is
therefore important for describing the observed H$\alpha$ structures of
\snr{0548}. Components associated with interior emission, nebular knots, or stellar
objects are excluded, while those tracing the Balmer-dominated
filaments are retained as shock-front components.

The positions of the two selected shock components define the opposite
SNR boundaries at each position angle. Their midpoint then provides one
estimate of the explosion center along that direction.


\subsection{Explosion Center and Its Uncertainty}
\label{sub:center}

Following the procedure described in Section~\ref{sub:procedure}, we
obtain 18 midpoint positions, $(x_i,y_i)$, from pairs of opposite
shock boundaries at different position angles. Here, $(x_i,y_i)$ denote
the pixel coordinates of the individual midpoints in the HST image. The
adopted SN explosion center is defined as the mean position of these
midpoints,
\begin{equation}
x_c = \frac{1}{N}\sum_{i=1}^{N}x_i,
\qquad
y_c = \frac{1}{N}\sum_{i=1}^{N}y_i,
\end{equation}
where $N=18$. The mean pixel position, $(x_c,y_c)$, is then converted
to R.A. and decl. using the WCS information of the HST image.

The distance of each midpoint from the mean position is
\begin{equation}
r_i =
\sqrt{(x_i-x_c)^2+(y_i-y_c)^2}.
\end{equation}
To describe the two-dimensional scatter of the midpoint positions, we define the circularized variance as
\begin{equation}
\sigma_{\rm pix}^2
=
\frac{\sigma_x^2+\sigma_y^2}{2},
\end{equation}
where
\begin{equation}
\sigma_x^2
=
\frac{\sum_{i=1}^{N}(x_i-x_c)^2}{N-1},
\qquad
\sigma_y^2
=
\frac{\sum_{i=1}^{N}(y_i-y_c)^2}{N-1}.
\end{equation}
Thus, the positional uncertainty of the explosion center is estimated
from the scatter of the midpoint positions as
\begin{equation}
\sigma_{\rm pix}
=
\sqrt{
\frac{
\displaystyle\sum_{i=1}^{N}
\left[(x_i-x_c)^2+(y_i-y_c)^2\right]
}
{2(N-1)}
}
=
\sqrt{
\frac{\displaystyle\sum_{i=1}^{N}r_i^2}
{2(N-1)}
}.
\label{eq:center_sigma}
\end{equation}
Here, the factor of 2 results from averaging the variances in the two
spatial dimensions.
The corresponding angular uncertainty is
\begin{equation}
\sigma_{\rm cen}
=
0\farcs04\,\sigma_{\rm pix}.
\end{equation}
The quantity $\sigma_{\rm cen}$ characterizes the scatter of the
midpoint positions and therefore mainly reflects the geometry and
asymmetry of the Balmer shell. It should not be interpreted as the
statistical error on the mean center.

We describe the positional uncertainty of the explosion center with a
two-dimensional Gaussian distribution. The uncertainty radius enclosing a probability $P$ is
\begin{equation}
r_P =
\sigma_{\rm cen}\sqrt{-2\ln(1-P)}.
\end{equation}
Thus, enclosed probabilities of 68.27\%, 95.45\%, and 99.73\%
correspond to radii of $1.515\sigma_{\rm cen}$,
$2.486\sigma_{\rm cen}$, and $3.439\sigma_{\rm cen}$, respectively.

For \snr{0548}, the revised explosion center is located at R.A.
$=$ 5:47:48.5097 and decl. $=$ -70:24:53.604 (J2000), with
$\sigma_{\rm cen}=5\farcs30$. The corresponding enclosed-probability
radii are $r_{68.27}=8\farcs03$, $r_{95.45}=13\farcs18$, and
$r_{99.73}=18\farcs24$, as listed in Table~\ref{tab:search_radii}.


\begin{table}
\centering
\caption{Search radii for a two-dimensional Gaussian distribution.}
\label{tab:search_radii}
\begin{tabular}{ccccc}
\hline
$P_{\rm enc}$ &
$\sigma$ factor &
Center Uncertainty &
$R_{\rm MS}$ &
$R_{\rm He}$ \\
(\%) & & (arcsec) & (arcsec) & (arcsec) \\
\hline
68.27 & 1.515 & 8.03  & 19.43 & 38.83\\
95.45 & 2.486 & 13.18 & 24.58 & 43.98\\
99.73 & 3.439 & 18.24 & 29.64 & 49.04\\
\hline
\end{tabular}
\tablecomments{The revised explosion center is located at R.A. $=5{:}47{:}48.5097$ and decl. $=-70{:}24{:}53.604$ (J2000).}
\end{table}

\begin{deluxetable*}{cccccccccc}
\tabletypesize{\scriptsize}
\tablecaption{Photometry of Selected Stars in the 99.73\% Search Region }
\tablehead{
\colhead{Star} &
\colhead{R.A. (J2000)} &
\colhead{Decl. (J2000)} &
\colhead{F475W} &
\colhead{F555W} &
\colhead{F814W} &
\colhead{F475W--F555W} &
\colhead{F555W--F814W} &
\colhead{$r$} &
\colhead{$P_{\rm enc}$} \\
\colhead{} &
\colhead{} &
\colhead{} &
\colhead{(mag)} &
\colhead{(mag)} &
\colhead{(mag)} &
\colhead{(mag)} &
\colhead{(mag)} &
\colhead{(arcsec)} &
\colhead{}
}
\startdata
9   & 05:47:47.979 & -70:24:56.27 & $18.95\pm0.00$ & $18.56\pm0.00$ & $17.48\pm0.00$ & $0.39\pm0.00$ & $1.08\pm0.00$ & 3.76 & 68.27\% \\
25  & 05:47:49.309 & -70:24:57.82 & $17.72\pm0.00$ & $17.11\pm0.01$ & $15.66\pm0.01$ & $0.61\pm0.01$ & $1.45\pm0.01$ & 5.80 & 68.27\% \\
18  & 05:47:49.574 & -70:24:50.30 & $20.41\pm0.00$ & $19.97\pm0.00$ & $18.73\pm0.00$ & $0.44\pm0.00$ & $1.25\pm0.00$ & 6.29 & 68.27\% \\
36  & 05:47:47.905 & -70:25:00.02 & $20.48\pm0.00$ & $20.04\pm0.00$ & $18.83\pm0.00$ & $0.44\pm0.00$ & $1.21\pm0.00$ & 7.08 & 68.27\% \\
33  & 05:47:47.117 & -70:24:48.58 & $20.34\pm0.00$ & $19.89\pm0.00$ & $18.59\pm0.00$ & $0.45\pm0.00$ & $1.30\pm0.00$ & 8.64 & 68.27\% \\
50  & 05:47:49.225 & -70:24:44.59 & $20.38\pm0.00$ & $19.93\pm0.00$ & $18.65\pm0.00$ & $0.45\pm0.00$ & $1.28\pm0.00$ & 9.72 & 68.27\% \\
47  & 05:47:48.395 & -70:24:43.82 & $20.02\pm0.00$ & $19.58\pm0.00$ & $18.38\pm0.00$ & $0.44\pm0.00$ & $1.20\pm0.00$ & 9.82 & 68.27\% \\
85  & 05:47:47.205 & -70:25:02.29 & $19.91\pm0.00$ & $19.47\pm0.00$ & $18.25\pm0.00$ & $0.43\pm0.00$ & $1.23\pm0.00$ & 10.87 & 68.27\% \\
98  & 05:47:48.650 & -70:25:04.90 & $19.59\pm0.00$ & $19.24\pm0.00$ & $18.16\pm0.00$ & $0.34\pm0.00$ & $1.08\pm0.00$ & 11.29 & 68.27\% \\
78  & 05:47:47.914 & -70:24:41.52 & $19.34\pm0.00$ & $18.87\pm0.00$ & $17.61\pm0.00$ & $0.47\pm0.00$ & $1.26\pm0.00$ & 12.47 & 68.27\% \\
93  & 05:47:46.073 & -70:24:49.66 & $20.52\pm0.00$ & $20.03\pm0.00$ & $18.59\pm0.00$ & $0.49\pm0.01$ & $1.44\pm0.00$ & 12.88 & 68.27\% \\
138 & 05:47:46.000 & -70:25:00.68 & $20.06\pm0.00$ & $19.58\pm0.00$ & $18.27\pm0.00$ & $0.48\pm0.00$ & $1.31\pm0.00$ & 14.46 & 68.27\% \\
120 & 05:47:46.158 & -70:24:45.12 & $18.14\pm0.01$ & $17.53\pm0.01$ & $15.91\pm0.01$ & $0.61\pm0.01$ & $1.62\pm0.01$ & 14.57 & 68.27\% \\
136 & 05:47:51.359 & -70:24:49.77 & $18.30\pm0.00$ & $17.64\pm0.01$ & $15.96\pm0.01$ & $0.65\pm0.01$ & $1.68\pm0.01$ & 14.82 & 68.27\% \\
170 & 05:47:49.370 & -70:24:36.66 & $20.33\pm0.00$ & $19.83\pm0.00$ & $18.49\pm0.00$ & $0.50\pm0.00$ & $1.34\pm0.00$ & 17.50 & 68.27\% \\
253 & 05:47:48.559 & -70:25:12.23 & $19.83\pm0.00$ & $19.42\pm0.00$ & $18.21\pm0.00$ & $0.41\pm0.00$ & $1.21\pm0.00$ & 18.59 & 68.27\% \\
209 & 05:47:46.947 & -70:24:36.20 & $19.81\pm0.00$ & $19.43\pm0.00$ & $18.29\pm0.00$ & $0.38\pm0.00$ & $1.14\pm0.00$ & 19.11 & 68.27\% \\
218 & 05:47:49.469 & -70:24:34.72 & $18.09\pm0.00$ & $17.66\pm0.00$ & $16.10\pm0.01$ & $0.44\pm0.00$ & $1.56\pm0.01$ & 19.51 & 95.45\% \\
245 & 05:47:49.215 & -70:24:33.40 & $20.62\pm0.00$ & $20.31\pm0.00$ & $19.26\pm0.00$ & $0.31\pm0.01$ & $1.05\pm0.00$ & 20.52 & 95.45\% \\
315 & 05:47:46.820 & -70:25:12.93 & $20.19\pm0.00$ & $19.82\pm0.00$ & $18.70\pm0.00$ & $0.37\pm0.00$ & $1.12\pm0.00$ & 21.09 & 95.45\% \\
271 & 05:47:51.705 & -70:24:39.73 & $19.32\pm0.00$ & $18.82\pm0.00$ & $17.48\pm0.00$ & $0.50\pm0.00$ & $1.35\pm0.00$ & 21.22 & 95.45\% \\
318 & 05:47:44.590 & -70:25:02.97 & $20.39\pm0.00$ & $19.90\pm0.00$ & $18.59\pm0.00$ & $0.49\pm0.01$ & $1.31\pm0.00$ & 21.81 & 95.45\% \\
278 & 05:47:49.447 & -70:24:32.12 & $19.84\pm0.00$ & $19.41\pm0.00$ & $18.23\pm0.00$ & $0.42\pm0.00$ & $1.19\pm0.00$ & 22.01 & 95.45\% \\
311 & 05:47:46.600 & -70:24:32.53 & $19.98\pm0.00$ & $19.57\pm0.00$ & $18.35\pm0.00$ & $0.41\pm0.00$ & $1.22\pm0.00$ & 23.17 & 95.45\% \\
380 & 05:47:49.150 & -70:25:16.69 & $17.49\pm0.01$ & $16.83\pm0.00$ & $15.04\pm0.00$ & $0.66\pm0.01$ & $1.79\pm0.01$ & 23.27 & 95.45\% \\
360 & 05:47:53.132 & -70:24:48.88 & $20.26\pm0.00$ & $19.76\pm0.00$ & $18.40\pm0.00$ & $0.50\pm0.00$ & $1.36\pm0.00$ & 23.70 & 95.45\% \\
368 & 05:47:43.884 & -70:24:59.32 & $20.08\pm0.00$ & $19.77\pm0.00$ & $18.74\pm0.00$ & $0.30\pm0.00$ & $1.03\pm0.00$ & 23.94 & 95.45\% \\
343 & 05:47:48.550 & -70:24:29.29 & $19.89\pm0.00$ & $19.54\pm0.00$ & $18.42\pm0.00$ & $0.35\pm0.00$ & $1.12\pm0.00$ & 24.32 & 95.45\% \\
365 & 05:47:52.180 & -70:24:37.58 & $20.03\pm0.00$ & $19.60\pm0.00$ & $18.38\pm0.00$ & $0.43\pm0.00$ & $1.22\pm0.00$ & 24.44 & 95.45\% \\
370 & 05:47:51.536 & -70:24:33.97 & $17.07\pm0.01$ & $16.59\pm0.00$ & $15.34\pm0.00$ & $0.48\pm0.01$ & $1.25\pm0.01$ & 24.84 & 99.73\% \\
377 & 05:47:49.886 & -70:24:29.13 & $17.57\pm0.00$ & $16.76\pm0.00$ & $14.97\pm0.00$ & $0.81\pm0.00$ & $1.78\pm0.01$ & 25.44 & 99.73\% \\
475 & 05:47:43.705 & -70:25:06.37 & $19.84\pm0.00$ & $19.41\pm0.00$ & $18.17\pm0.00$ & $0.43\pm0.00$ & $1.24\pm0.00$ & 27.31 & 99.73\% \\
450 & 05:47:45.830 & -70:24:29.33 & $20.23\pm0.00$ & $19.78\pm0.00$ & $18.47\pm0.00$ & $0.45\pm0.00$ & $1.31\pm0.00$ & 27.77 & 99.73\% \\
494 & 05:47:53.659 & -70:25:03.76 & $20.01\pm0.00$ & $19.63\pm0.00$ & $18.52\pm0.00$ & $0.38\pm0.00$ & $1.11\pm0.00$ & 27.78 & 99.73\% \\
516 & 05:47:51.980 & -70:25:15.65 & $20.18\pm0.00$ & $19.78\pm0.00$ & $18.58\pm0.00$ & $0.41\pm0.00$ & $1.20\pm0.00$ & 28.08 & 99.73\% \\
\enddata
\tablecomments{ The star numbers are adopted from \citet{Li2019}. The quoted photometric uncertainties are the formal DOLPHOT uncertainties. Values of 0.00 mag result from rounding to two decimal places and indicate uncertainties smaller than 0.005 mag. The angular separation $r$ is measured from the revised explosion center at R.A. $=5{:}47{:}48.5097$ and decl. $=-70{:}24{:}53.604$ (J2000). $P_{\rm enc}$ indicates the smallest enclosed-probability search region containing each star. For example, $P_{\rm enc}=95.45\%$ indicates that the star lies within the 95.45\% search region but outside the 68.27\% region.}
\label{tab:photometry_li2019}
\end{deluxetable*}

\subsection{Search Radii}
\label{sec:radii}

In \citet{Li2019}, search radii of 5.0 pc ($20\arcsec$) and
10.0 pc ($40\arcsec$) were adopted for surviving MS and helium-star
companions, respectively. \citet{Hendrick2003} derived a Sedov age of approximately
7,100 yr for \snr{0548}, while also describing it as an
approximately 10,000 yr old remnant. No uncertainty was
quoted for the 7,100 yr estimate. To be conservative,
we adopt 10,000 yr as an upper limit on the remnant age
when defining the search regions. At this age, the search
radii used in \citet{Li2019} correspond to transverse
velocities of about 500 and 1,000 km s$^{-1}$, respectively.

For comparison, the predicted maximum velocities of surviving MS and
helium-star companions are 270 and 730 km s$^{-1}$, corresponding to
travel distances of only about 2.8 pc and 7.5 pc, respectively
\citep{Pan2010, Pan2012a, Pan2012b, Pan2013, Pan2014}.
The corresponding angular travel distances are calculated as
\begin{equation}
\theta_{\rm tr}=206265\arcsec\frac{d_{\rm tr}}{D_{\rm LMC}},
\end{equation}
where $d_{\rm tr}=v_{\rm comp}t_{\rm age}$,
$t_{\rm age}=10,000$ yr, and $D_{\rm LMC}=50$ kpc, with
$d_{\rm tr}$ and $D_{\rm LMC}$ expressed in the same units.
This gives angular travel distances of $11\farcs4$ and
$30\farcs8$, respectively.
The search
radii adopted in \citet{Li2019} were therefore much larger than the
expected distances that the companions could travel. This was because
the positional uncertainty of the explosion center had not been
quantified at that time.

For RG companions, the expected velocities are even lower. At the time
of \citet{Li2019}, detailed models of surviving RG companions in the
symbiotic channel were not yet available. \citet{Wang2025} now predict
a final orbital velocity of about 79 km s$^{-1}$ for such companions.
Even when a kick velocity of $\lesssim30$ km s$^{-1}$
\citep{Pan2012a, Pan2014} is included, the distance traveled by a
surviving RG companion remains smaller than the distances expected for
surviving MS and helium-star companions. We therefore adopt the MS-based primary search radius as a conservative upper limit when assessing possible symbiotic-channel companions.

In this study, the positional uncertainty of the explosion center has
been quantified. We therefore redefine the surviving-companion search
regions by combining the positional-uncertainty radius of the explosion
center, $r_{\rm cen}$, with the maximum expected angular distance
traveled by the companion. For surviving MS and helium-star companions, these distances are approximately $11\farcs4$ and $30\farcs8$,
respectively. The MS-companion case defines the primary search region,
while the helium-star case defines the secondary search region. The
corresponding circular search radii are therefore
\begin{equation}
R_{\rm MS}=r_{\rm cen}+11\farcs4,
\end{equation}
and
\begin{equation}
R_{\rm He}=r_{\rm cen}+30\farcs8.
\end{equation}

Because \snr{0548} is relatively old, a surviving companion could have
traveled a relatively large distance, resulting in search regions that
contain many candidate stars \citep{Li2019}. We therefore consider three
enclosed-probability levels of the explosion-center uncertainty, 
68.27\%, 95.45\%, and 99.73\%, to progressively constrain the candidate stars.
A higher enclosed-probability level corresponds to a larger uncertainty
radius. Therefore, candidate stars appearing only at higher probability
levels are located farther from the explosion center and are less
favored as surviving companions.

\begin{figure*}[]
    \includegraphics[width=0.5\textwidth]{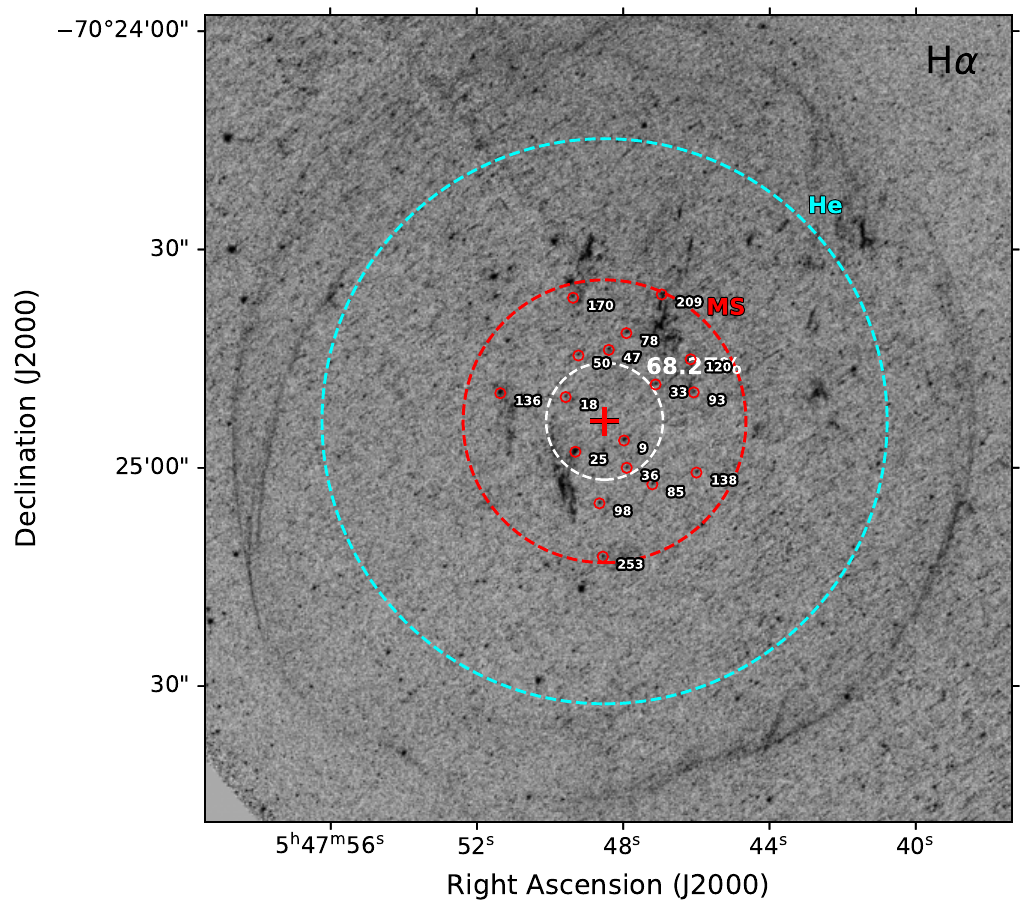}
    \includegraphics[width=0.5\textwidth]{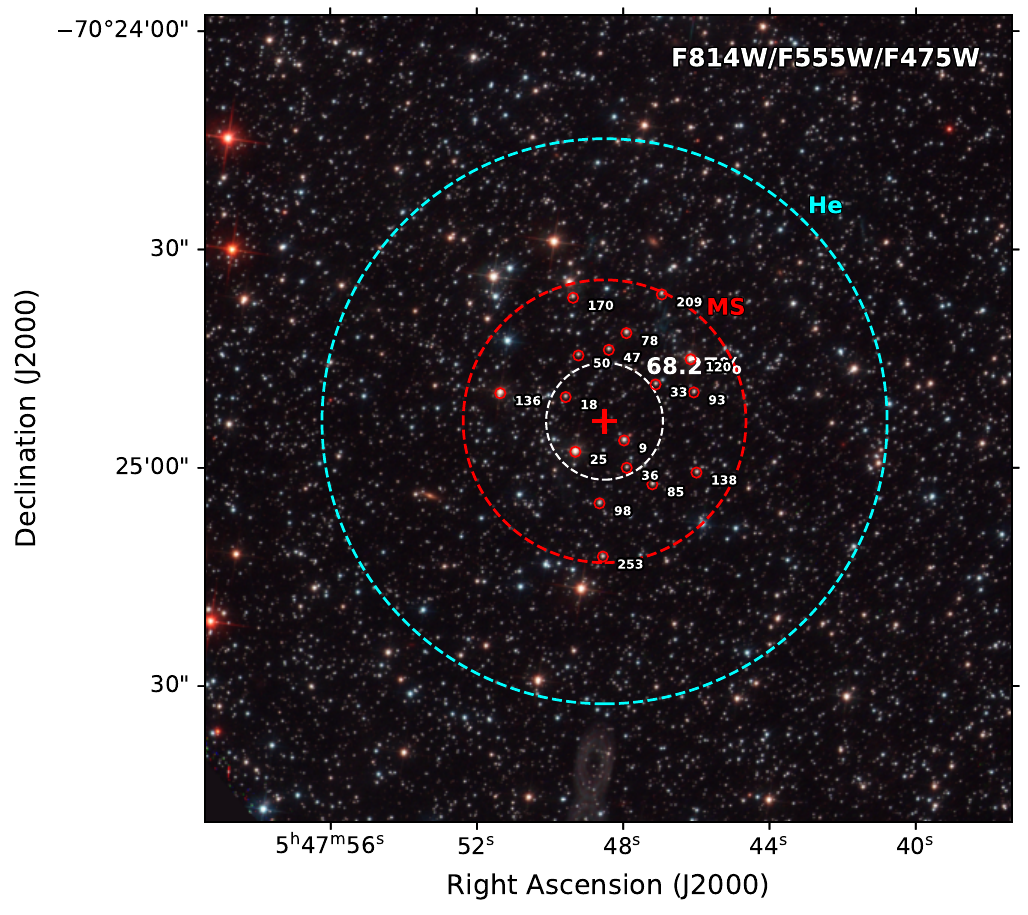}
    \caption{ Left: HST \ha\ image of \snr{0548}. Right: Color-composite image of
\snr{0548}, with F475W in blue, F555W in green, and F814W in red.
The red cross marks the revised explosion center. The red and cyan dashed
circles indicate the MS and helium-star search radii, respectively. The
white dashed circle indicates the 68.27\% explosion-center uncertainty
region. Stars within the MS-companion search
radius are marked with red circles.}
    \label{fig:SNR0548_Halpha_search_radii_68.27}
\end{figure*}

For the 68.27\%, 95.45\%, and 99.73\% enclosed-probability levels,
the positional-uncertainty radii of the explosion center are
$8\farcs03$, $13\farcs18$, and $18\farcs24$, respectively.  These give
MS-companion search radii of $19\farcs43$, $24\farcs58$, and
$29\farcs64$, and helium-star search radii of $38\farcs83$,
$43\farcs98$, and $49\farcs04$, respectively. These values are
summarized in Table~\ref{tab:search_radii}. As an example, the
68.27\% search regions are shown in
Figure~\ref{fig:SNR0548_Halpha_search_radii_68.27}.


\begin{figure*}[]
    \includegraphics[width=0.5\textwidth]{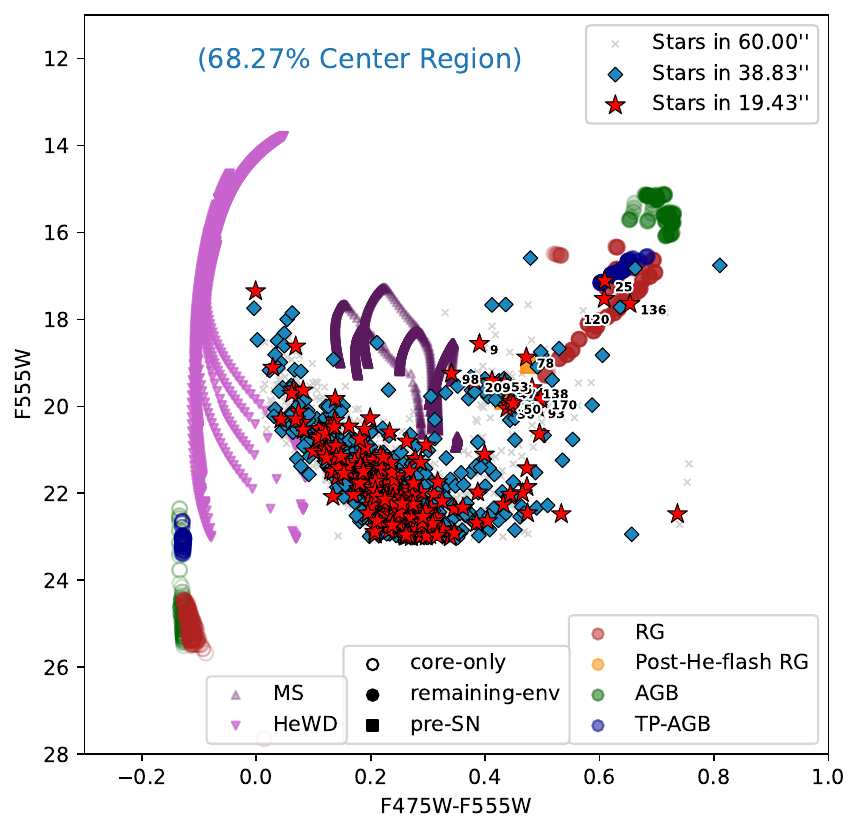}
    \includegraphics[width=0.5\textwidth]{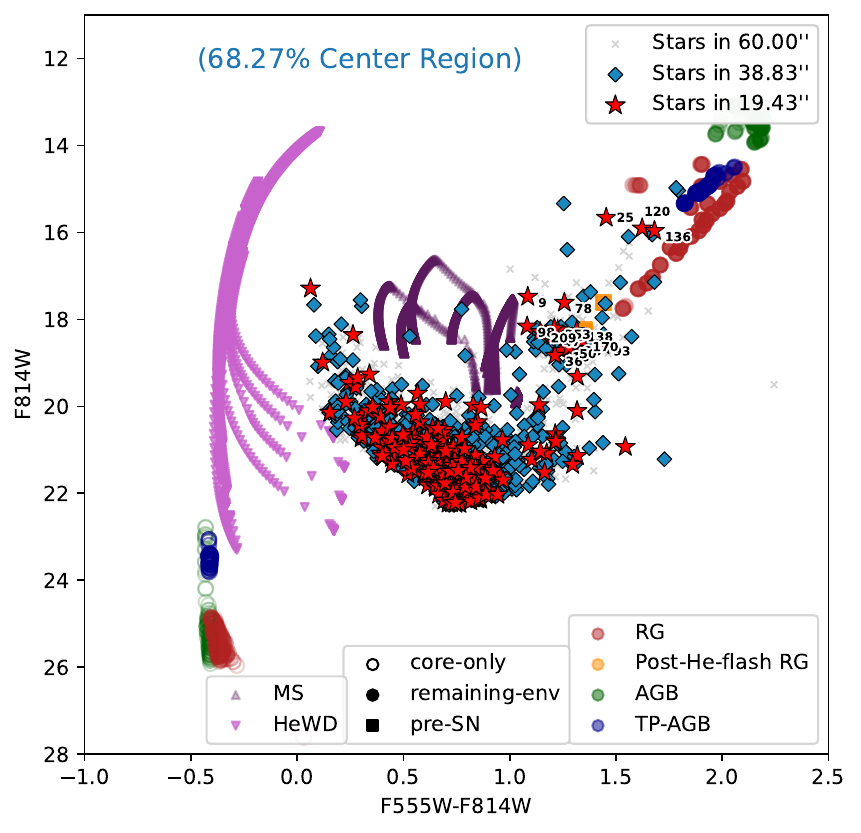}
    \caption{ CMDs of stars projected within and near the 68.27\% search
regions of \snr{0548}. Left: The F555W versus F475W--F555W CMD. Right: The
F814W versus F555W--F814W CMD. The post-impact evolutionary models for surviving
MS and helium-star companions, together with the symbiotic-channel
models, are overplotted for comparison.}
    \label{fig:0548_cmd_68}
\end{figure*}


\begin{figure*}[]
    \includegraphics[width=0.5\textwidth]{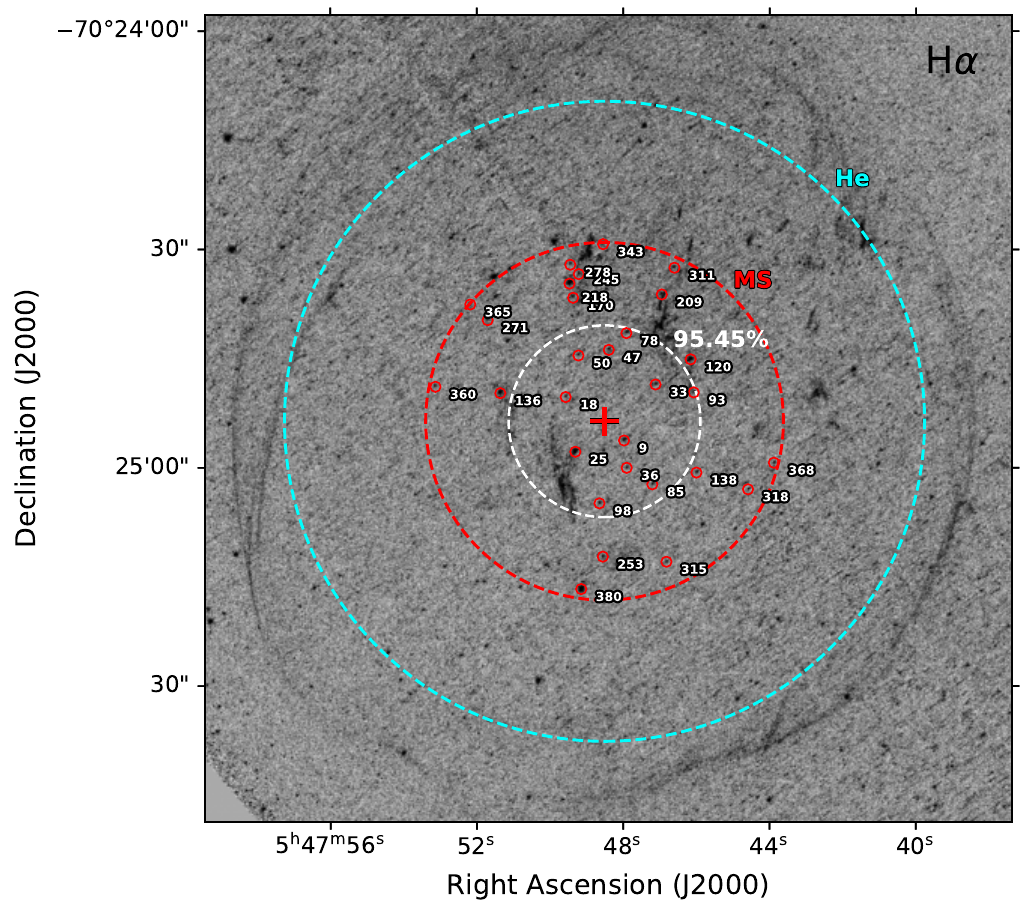}
    \includegraphics[width=0.5\textwidth]{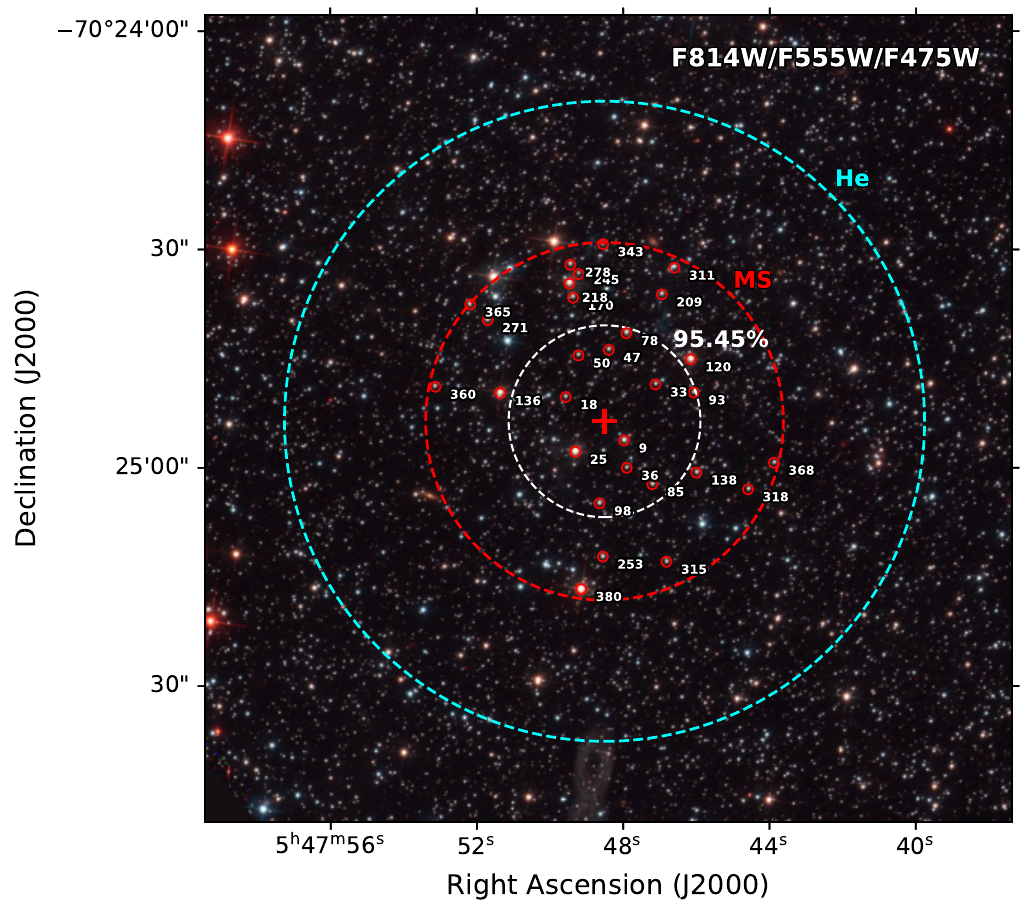}
    \caption{ Same as Figure~\ref{fig:SNR0548_Halpha_search_radii_68.27},
but for the 95.45\% search region. }
    \label{fig:SNR0548_Halpha_search_radii_95.45}
\end{figure*}

\begin{figure*}[]
    \includegraphics[width=0.5\textwidth]{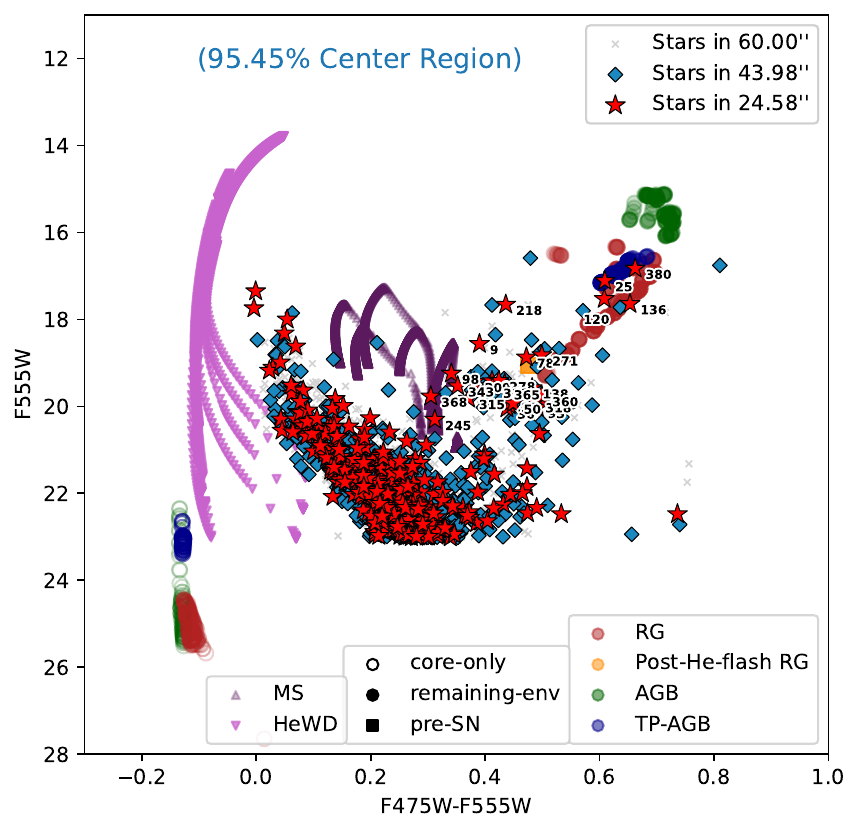}
    \includegraphics[width=0.5\textwidth]{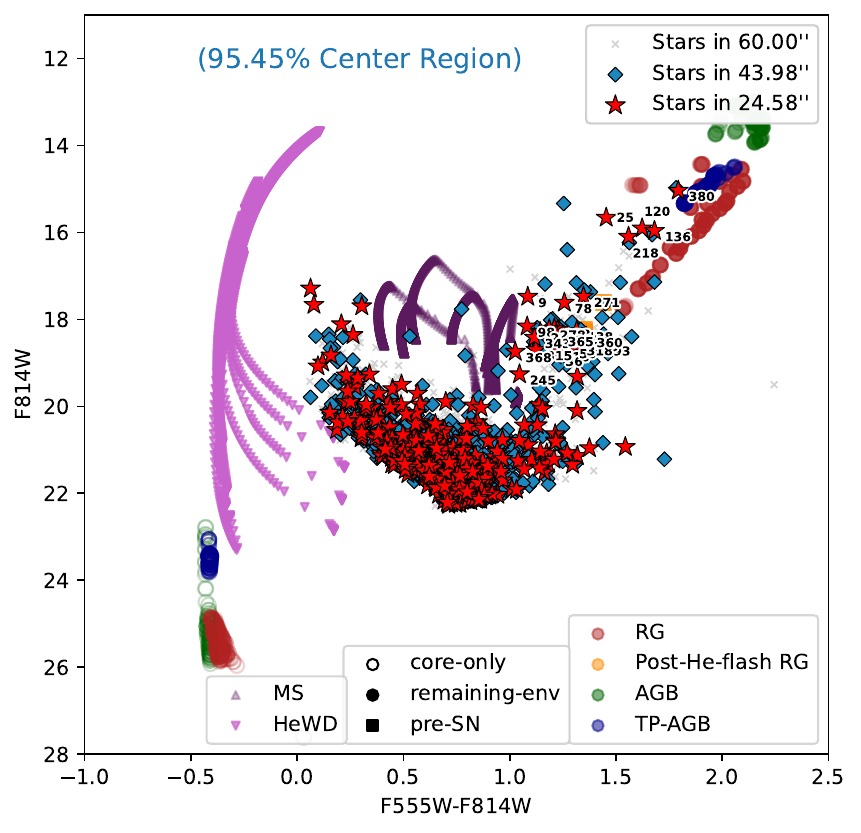}
    \caption{ Same as Figure~\ref{fig:0548_cmd_68}, but for the 95.45\% search region.}
    \label{fig:0548_cmd_95}
\end{figure*}


\begin{figure*}[]
    \includegraphics[width=0.5\textwidth]{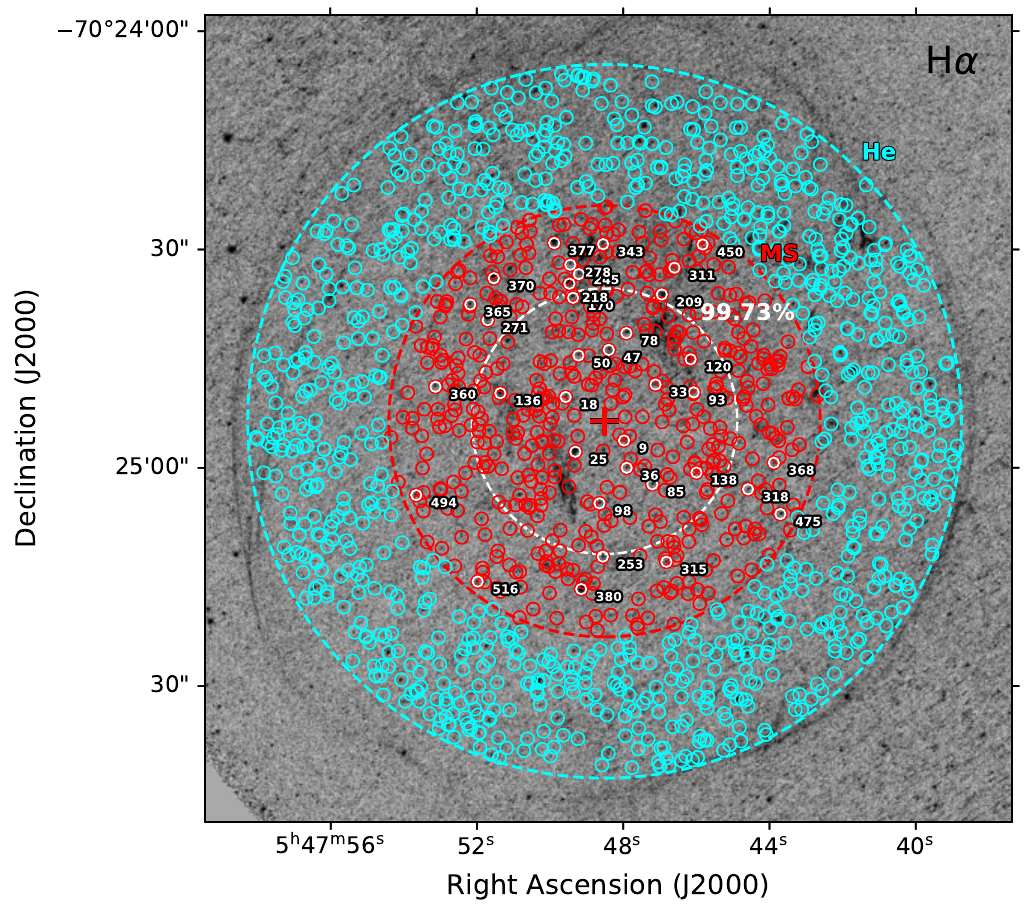}
    \includegraphics[width=0.5\textwidth]{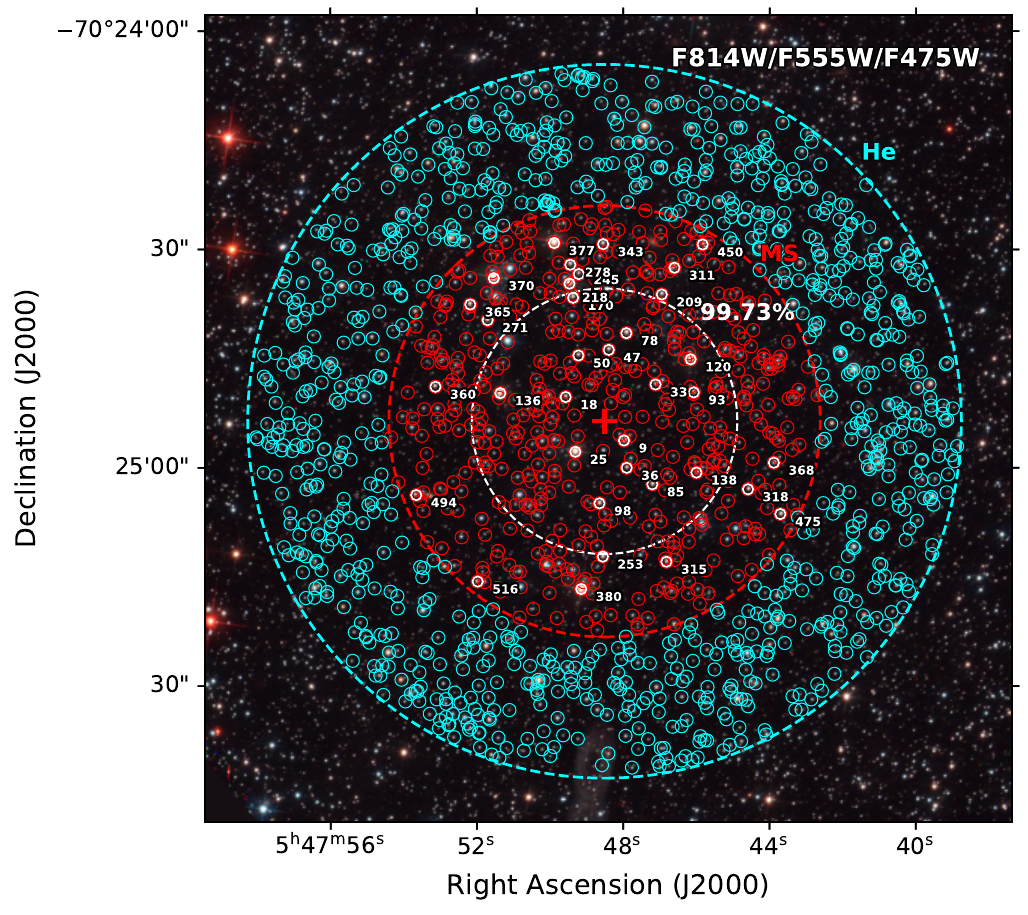}
    \caption{ Same as Figure~\ref{fig:SNR0548_Halpha_search_radii_68.27},
but for the 99.73\% search region. Stars within the MS-companion search
radius are marked with red circles, while stars between the MS-companion
and helium-star search radii are marked with cyan circles.} 
    \label{fig:SNR0548_Halpha_search_radii_99.73}
\end{figure*}

\begin{figure*}[]
    \includegraphics[width=0.5\textwidth]{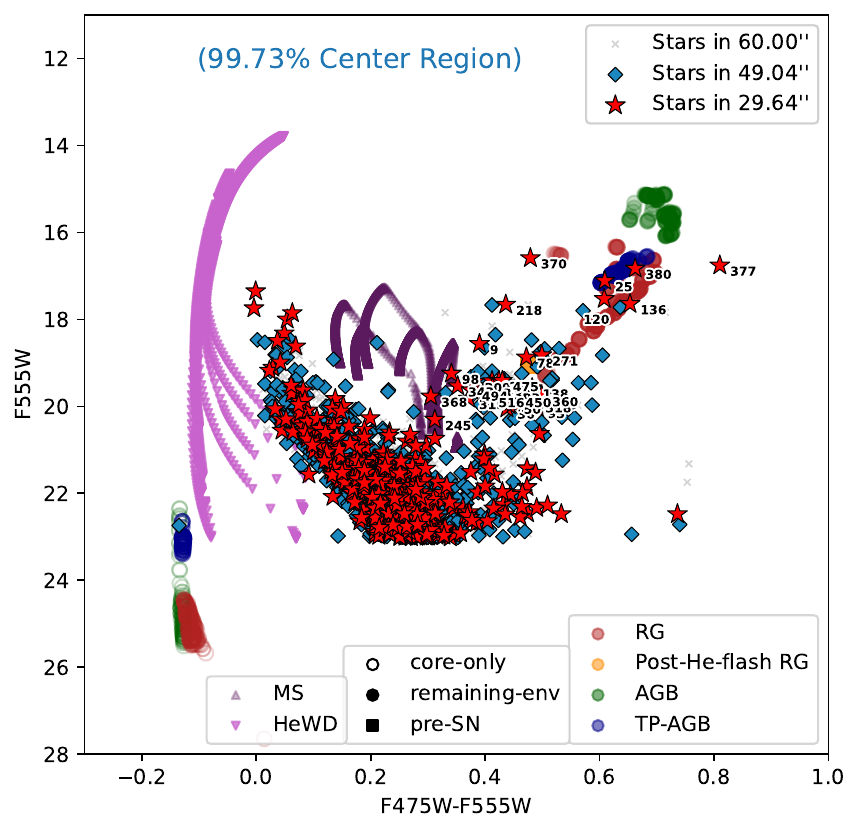}
    \includegraphics[width=0.5\textwidth]{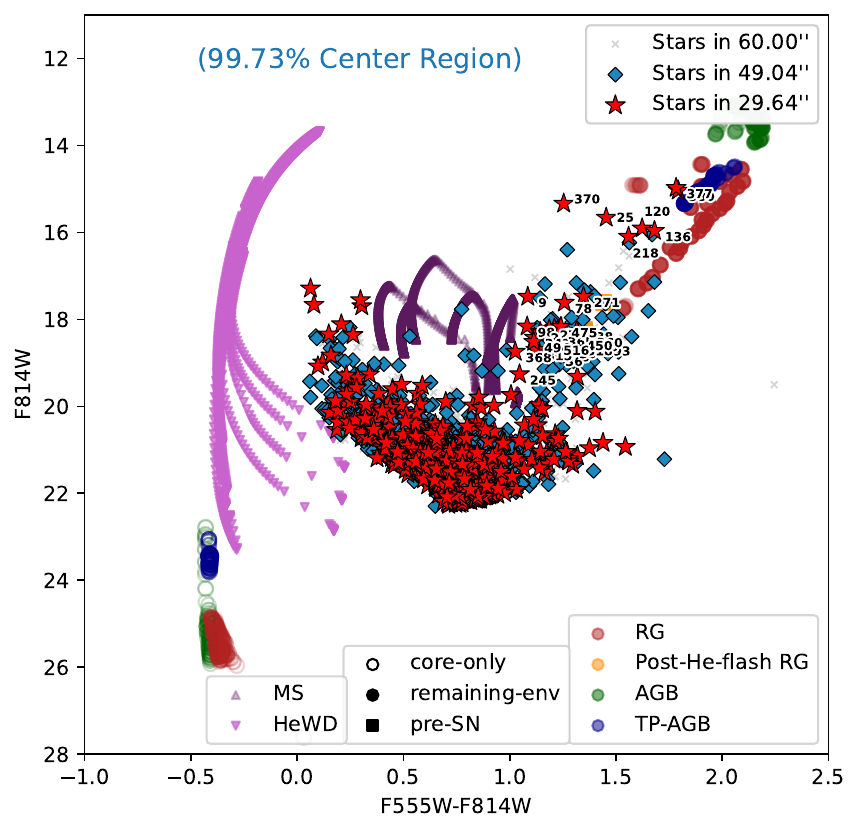}
    \caption{ Same as Figure~\ref{fig:0548_cmd_68}, but for the 99.73\% search region.}
    \label{fig:0548_cmd_997}
\end{figure*}

\begin{figure*}[]
    \includegraphics[width=1\textwidth]{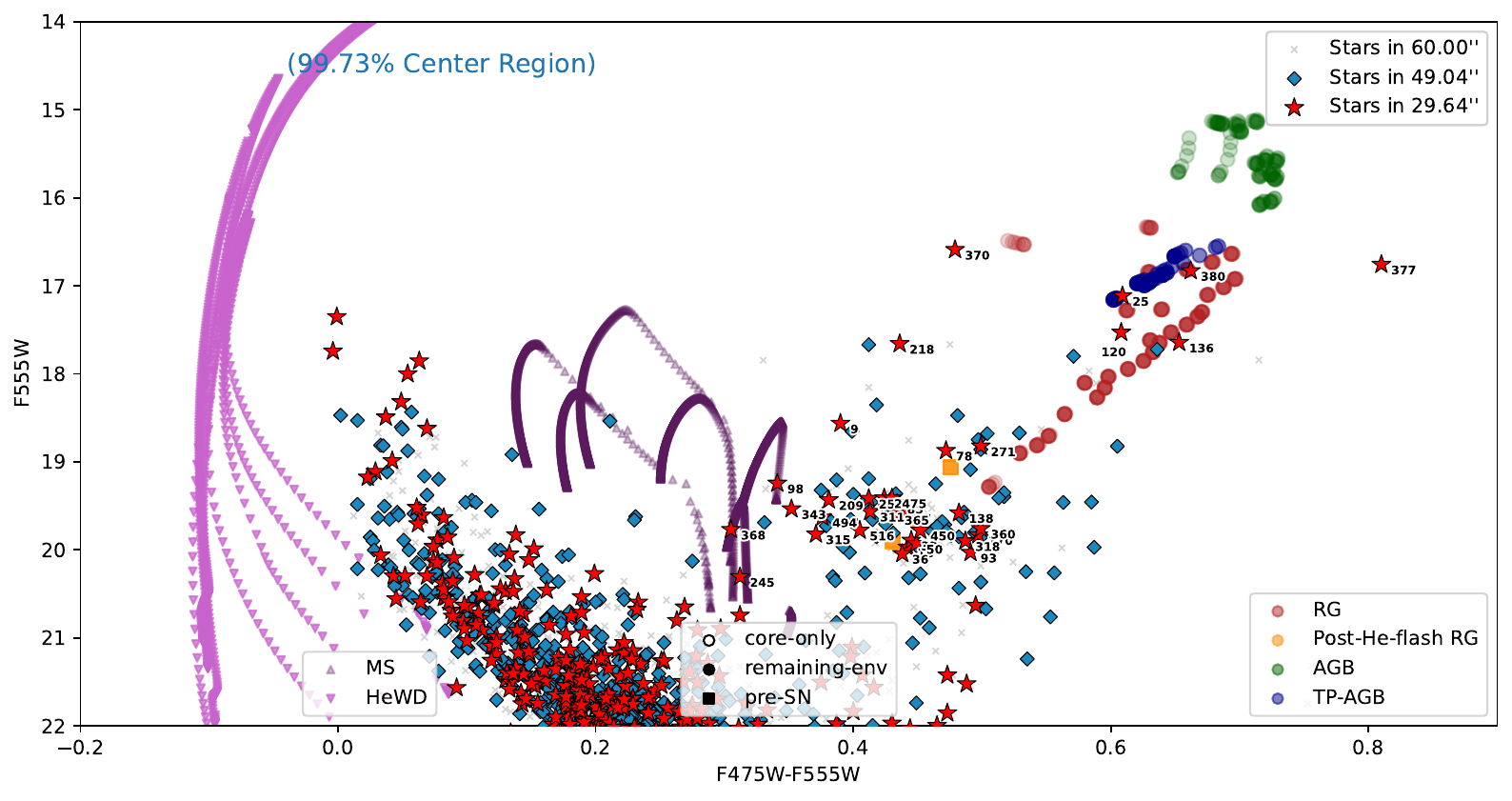}
    \includegraphics[width=1\textwidth]{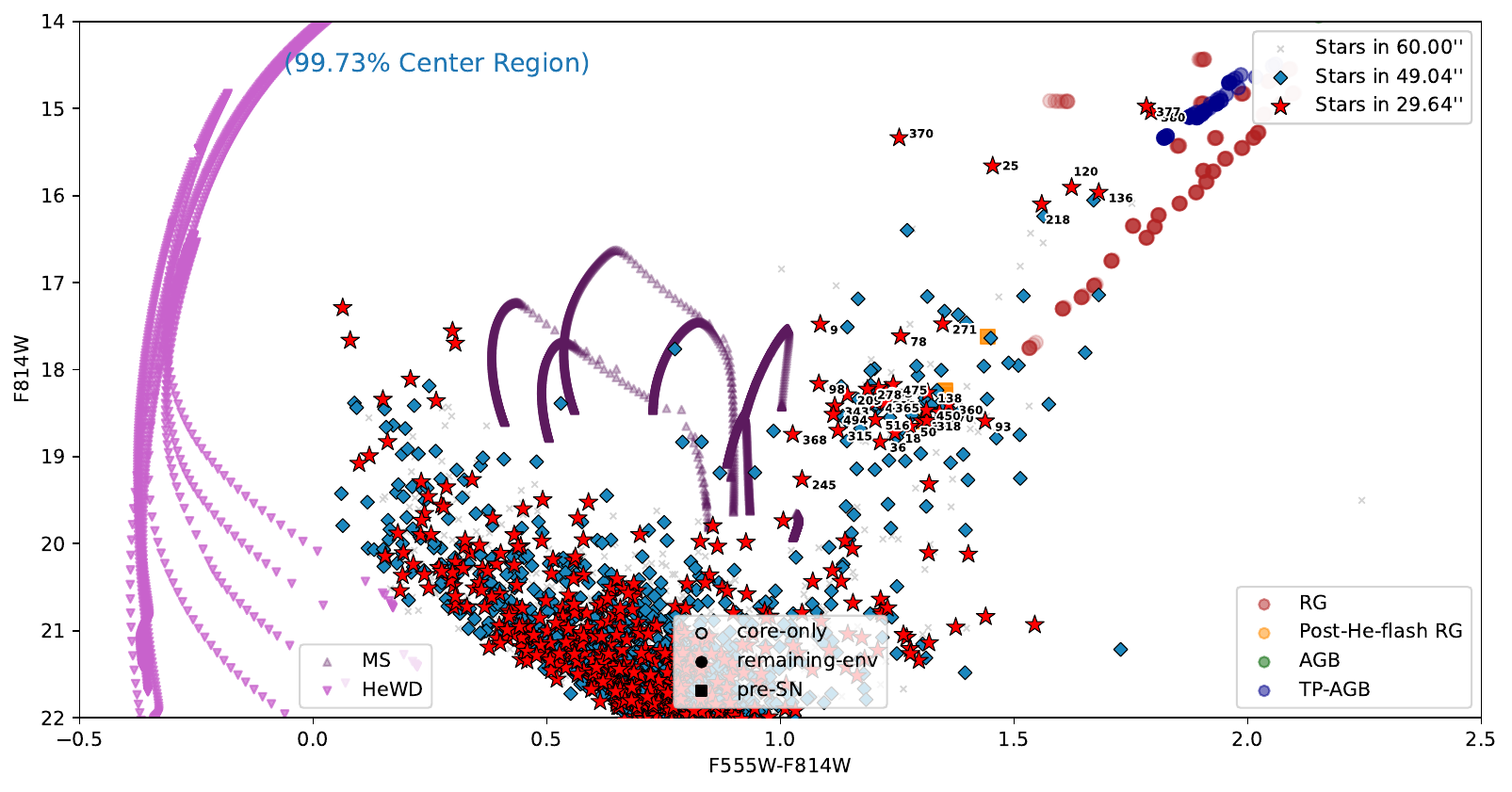}
    \caption{ Same as Figure~\ref{fig:0548_cmd_997}, but showing close-up views of the CMDs.}
    \label{fig:0548_cmd_997_closeup}
\end{figure*}

\section{\bf Surviving Companion Search} \label{sec:search}  

To identify possible surviving companions of the SN Ia progenitor, we
compare the photometric properties of the candidate stars with
theoretical surviving-companion models in the CMDs.
In our previous study of \snr{0548}, \citet{Li2019} considered
post-impact evolutionary models for surviving MS and helium-star
companions \citep{Pan2010, Pan2012a, Pan2012b, Pan2013, Pan2014}.
In this work, we incorporate the symbiotic-channel models for 
SN Ia progenitor, which include RG, AGB, TP-AGB, and post-He-flash RG companions \citep{Wang2025}. We adopt a distance modulus of 18.5 for the LMC and apply no extinction correction, consistent with our previous analyses \citep{Li2017, Li2019, Litke2017}.

\subsection{Symbiotic-Channel Models}

To better understand the symbiotic-channel models of \citet{Wang2025}, we plot them on the CMDs and discuss their physical properties and parameter ranges. As an example, the symbiotic-channel models are shown in the CMDs in
Figure~\ref{fig:0548_cmd_68}, together with stars within the
68.27\% search regions.

The locations of the RG and TP-AGB models in the CMDs show systematic
trends with their physical parameters. From the lower-left to the
upper-right of the model loci, the models generally become brighter
and redder, with larger stellar radii, lower surface gravities, and
slightly lower effective temperatures. 

The RG models considered here span initial companion masses of
$0.8$--$2.2\,M_\odot$, final masses of $0.31$--$0.46\,M_\odot$,
and $\log(P/{\rm day})=1.3$--2.7. 
Here, $P$ is the orbital period,
$g$ is the surface gravity, $R$ is the stellar radius, and $T_{\rm eff}$
is the effective temperature. 
Their stellar parameters cover
$\log g=-0.12$--1.45, $\log(R/R_\odot)=1.24$--2.11, and
$\log(T_{\rm eff}/{\rm K})=3.52$--3.62. 

A small group of RG models appears separated toward the upper-left of
the RG branch. These models correspond to the low-mass
($M_{\rm initial}=0.8\,M_\odot$), long-period ($\log(P/{\rm day})=2.5$)
sequence and have relatively high effective temperatures,
$\log(T_{\rm eff}/{\rm K})\simeq3.61$, making them appear bluer while remaining at comparable luminosities.

The TP-AGB models occupy a
narrower range, with initial companion masses of $2.1$--$2.6\,M_\odot$,
final masses of $0.52$--$0.55\,M_\odot$, and $\log(P/{\rm day})=2.0$--2.3.
Their stellar parameters cover $\log g=0.08$--0.46,
$\log(R/R_\odot)=1.85$--2.05, and
$\log(T_{\rm eff}/{\rm K})=3.54$--3.57.

The post-He-flash RG models represent systems in
which the companion has experienced a He flash before the SN explosion.
The He flash causes the companion to contract substantially, resulting
in a much smaller stellar radius. 
These systems have large ratios of binary separation to companion
radius, so the SN impact on the companion is expected to be small. 
As a result, their
post-impact photometric properties are expected to remain close to their
pre-SN states.

\subsection{Color--Magnitude Diagrams}

We consider stars that are sufficiently bright to be plausible
surviving companions of the SN Ia progenitor. \citet{Schaefer2012}
suggested that a surviving companion would have F555W$<22.7$ mag at the
distance of the LMC. In \snr{0548}, we examine all candidate stars
brighter than F555W$=23.0$ mag within the primary and secondary search
radii for the 68.27\%, 95.45\%, and 99.73\% enclosed-probability
levels. Because \snr{0548} is relatively old and its search regions
contain many candidate stars, considering all three enclosed-probability
levels helps to progressively constrain the surviving-companion
candidates. 

Candidate stars within the search regions defined for each of the
three enclosed-probability levels are shown in the F555W versus F475W--F555W
and F814W versus F555W--F814W CMDs.
The post-impact evolutionary models for surviving MS and helium-star
companions \citep{Pan2010, Pan2012a, Pan2012b, Pan2013, Pan2014},
together with the symbiotic-channel models of \citet{Wang2025}, are
overplotted for comparison. Stars within a radius of $60\arcsec$ are
also shown to illustrate the underlying stellar population.

To facilitate comparison with \citet{Li2019}, we retain the same star
numbering adopted in that study, in which stars were numbered in order
of increasing distance from the previously adopted explosion center.
The photometric properties of the candidate stars discussed below are
summarized in Table~\ref{tab:photometry_li2019}. We examine these
candidates for each of the three enclosed-probability levels below.

For the 68.27\% enclosed-probability level, the primary MS-companion search radius is $19\farcs43$, while the secondary helium-star search radius is $38\farcs83$. The secondary search region covers a substantial
fraction of the central projected area of the remnant, while most of the
outer H$\alpha$ shell remains outside the search region, as shown in
Figure~\ref{fig:SNR0548_Halpha_search_radii_68.27}. 
In the CMDs (Figure~\ref{fig:0548_cmd_68}), only one star within the
primary search region, Star 98 in \citet{Li2019}, lies on the
post-impact MS evolutionary tracks. Its position in the
F555W versus F475W--F555W CMD corresponds to a post-impact MS companion at an
evolutionary age of only $\sim110$ yr after the SN explosion. This is
much younger than the estimated age of \snr{0548}, $\sim10,000$ yr
\citep{Hendrick2003}. Its photometric properties are therefore inconsistent
with the expected present-day position of a post-impact MS companion.
Three stars, Stars 25, 120, and 136 in \citet{Li2019}, are within the
primary search region and lie on or near the RG and TP-AGB models of
\citet{Wang2025} in the F555W versus F475W--F555W CMD. 
In addition, Stars 18, 33, 36, 47, 50, 78, 85, 93, 138, 170, 209, and 253 on the red side of the MS population and near the edge of the RG branch lie close to the post-He-flash RG models of \citet{Wang2025}.
Star 9 lies well above the red clump.

For the 95.45\% enclosed-probability level, the primary MS-companion search radius is $24\farcs58$, while the secondary helium-star search radius is $43\farcs98$. The secondary search region covers most of the
projected area of the remnant, as shown in
Figure~\ref{fig:SNR0548_Halpha_search_radii_95.45}.
In the CMDs (Figure~\ref{fig:0548_cmd_95}), three stars within the
primary search region, Stars 98, 245, and 368 in \citet{Li2019},
overlap with the post-impact MS evolutionary tracks.
Stars 98 and 245 do not closely match the expected present-day
positions of the post-impact MS models, making them less promising
as surviving-companion candidates.
Star 368 lies close to the expected location of an MS model at
an evolutionary age of several thousand years. However, its position
also overlaps with younger evolutionary phases of other MS models,
making its evolutionary state difficult to distinguish from
photometry alone.
Furthermore, Star 368 lies close to the outer boundary of the 95.45\%
primary search region (Figure~\ref{fig:SNR0548_Halpha_search_radii_95.45}),
indicating its relatively large distance from the revised
explosion center.
In addition to Stars 25, 120, and 136 identified at the 68.27\%
enclosed-probability level, Star 380 in \citet{Li2019} lies on or near
the RG and TP-AGB models of \citet{Wang2025}. Stars 271, 278, 311, 315, 318, 343, 360, 365 
also lie near the edge of the RG branch and close to the post-He-flash
RG models of \citet{Wang2025}. Star 218 is also newly included and lies
well above the red clump.

For the 99.73\% enclosed-probability level, the primary MS-companion search radius is $29\farcs64$, while the secondary helium-star search radius is $49\farcs04$. The secondary search region covers nearly the
entire projected area of the remnant, with its radius approaching the
outer shell, as shown in
Figure~\ref{fig:SNR0548_Halpha_search_radii_99.73}.
For this probability level, we also mark all stars within the primary and
secondary search radii with circles in the H$\alpha$ and
color-composite images shown in
Figure~\ref{fig:SNR0548_Halpha_search_radii_99.73}.
In the CMDs (Figure~\ref{fig:0548_cmd_997}), three stars within the
primary search region, Stars 98, 245, and 368 in \citet{Li2019},
overlap with the post-impact MS evolutionary tracks.
Stars 25, 120, 136, and 380, already identified within the primary
search region at the 95.45\% enclosed-probability level, 
lie on or near the RG and TP-AGB models of \citet{Wang2025}. Star 377 is also newly included and lies close to the RG and TP-AGB models in the F814W versus F555W--F814W CMD, although it is located redward of these models in the F555W versus F475W--F555W CMD. Stars 450, 475, 494, and 516 also lie near the edge of the RG branch and close to the post-He-flash RG
models of \citet{Wang2025}. Star 370 is also newly included and lies well above the red clump. Thus, Stars 9, 218, and 370 lie well above the red clump within the primary search region at the 99.73\% enclosed-probability level. The stars lying above the red clump may be surviving-companion candidates
with unusual luminosities, foreground stars at closer distances,
unresolved binaries with blended light, or normal evolved stars in the
LMC. Close-up views of the CMDs are shown in Figure~\ref{fig:0548_cmd_997_closeup}.

In summary, we use the revised explosion center and the 68.27\%,
95.45\%, and 99.73\% enclosed-probability levels to progressively
constrain the surviving-companion candidates. 
Within the primary search region defined at the 99.73\%
enclosed-probability level, four groups of surviving-companion
candidates are identified. These include three MS candidates, Stars 98,
245, and 368; four RG/TP-AGB candidates, Stars 25, 120, 136, and 380; three
stars that lie well above the red clump, Stars 9, 218, and 370; and
a number of stars near the post-He-flash RG models or the edge of the RG
branch. From photometry alone, however, it remains challenging to
determine whether any of these stars is the surviving companion of the
SN progenitor.

\section{\bf Circumstellar Medium Mass} \label{sec:csm}  
The HST H$\alpha$ image of \snr{0548} shows several nebular
knots projected within the remnant, together with diffuse and
filamentary emission, as shown in Figure \ref{SNR0548_Halpha}. The brighter knots are concentrated mainly in the central and northwestern interior. 
Similar dense nebular knots have been identified in other young LMC SNRs Ia and interpreted as CSM. Their densities show substantial contrasts relative to the surrounding ambient medium, and their physical properties also appear to show an evolutionary effect with remnant age \citep{Li2021}. These properties favor a CSM interpretation, although an ISM origin has also been discussed and requires further observational constraints.

The H$\alpha$ surface brightness can be used to estimate the emission
measure and rms electron density of the nebular features, if their
emitting path lengths can be reasonably assumed. Following \citet{Li2017}, the H$\alpha$ surface brightness for ionized gas at $T \sim 10^4$ K can be expressed as
\begin{equation}
{\rm SB}
\simeq
1.9\times10^{-18} n_e^2 L_{\rm pc}
\ {\rm erg~cm^{-2}~s^{-1}~arcsec^{-2}},
\end{equation}
where $n_e$ is the rms electron density in cm$^{-3}$ and $L_{\rm pc}$
is the emitting path length along the line of sight in pc.

At the LMC systemic velocity, H$\alpha$ and [N II] $\lambda6548$ both fall within the F656N bandpass. Preliminary measurements based on the available WiFeS spectra presented in \citet{Li2021} give [N II] $\lambda6548$/H$\alpha \sim 0.03$--$0.07$, suggesting that the [N II] contribution is relatively small. However, the WiFeS observations do not cover all of the nebular knots, and we therefore do not apply a single [N II]/H$\alpha$ correction to the HST image. Following our previous analyses \citep{Li2017,Li2021}, we also do not apply an additional wavelength-dependent throughput or extinction correction. These assumptions introduce systematic uncertainties into the derived H$\alpha$ surface brightness. Since the derived electron density, and hence the estimated mass for a fixed geometry, scales approximately with the square root of the H$\alpha$ surface brightness, the mass estimate is less sensitive to these uncertainties.

The emission
measure is defined as
\begin{equation}
{\rm EM} = n_e^2 L.
\end{equation}
The emission measure is derived from the background-subtracted
H$\alpha$ surface brightness of each nebular feature, and the electron
density is then estimated by adopting an appropriate emitting path
length. We approximate each knot as an ellipse and measure its major and minor axes. The major and minor axes are then used to estimate the range of possible emitting path lengths. As a result, the electron densities of the nebular features in \snr{0548}
are approximately $400$--$2500$ cm$^{-3}$, consistent with the range
derived from WiFeS spectroscopy by \citet{Li2021}.

Using the derived densities and approximate volumes of the identified
nebular features, we estimate an upper limit to the detected ionized CSM mass in
\snr{0548} to be $\sim0.18$--$0.38$\msun, assuming a filling factor of
unity ($f=1$). Since the estimated mass scales as $\sqrt{f}$, we briefly consider whether the available observations can constrain $f$. However, the available WiFeS spectra presented in \citet{Li2021} cover only part of the nebular emission and do not provide [S II]-based densities for all of the individual HST knots. We therefore do not estimate a single filling factor for the entire knot population and adopt $f=1$ as an upper-limit case.
This estimate includes only the ionized material detected in
H$\alpha$ and may therefore underestimate the total CSM mass. The HST
H$\alpha$ emission of \snr{0548} is faint, and the low signal-to-noise
ratio makes it difficult to clearly separate all dense knots from the
shell and diffuse emission. Fainter or more diffuse CSM structures may therefore remain undetected.

The recombination timescale provides an additional reason why the detected ionized mass may underestimate the total CSM mass. For ionized gas at $\sim10^4$ K, the recombination timescale is approximately
\begin{equation}
t_{\rm rec} = (n_e \alpha_A)^{-1},
\end{equation}
where $\alpha_A$ is the hydrogen recombination coefficient. 
For the electron densities of
$\sim400$--$2500$ cm$^{-3}$ measured in \snr{0548}, the corresponding
recombination timescales are approximately $30$--$190$ yr, much shorter than the age of the remnant.
The ionized emission can therefore evolve on relatively short timescales.
The observed H$\alpha$ emission
therefore requires relatively recent ionization, most naturally
associated with the passage of the SN shock through the dense material
\citep{Li2017, Li2021}. Some dense CSM
may thus already have recombined and become weak or invisible in the H$\alpha$ emission. The total CSM mass could therefore be
higher than the directly estimated ionized mass.

The high densities and strong density contrasts of these nebular features, together with the evolutionary effect with remnant age, favor a CSM interpretation \citep{Li2021}. Under this interpretation, the substantial amount of dense CSM suggests significant mass loss from the progenitor system before the SN explosion. The derived CSM mass can therefore provide an additional constraint on the possible progenitor systems discussed in the surviving companion search. Further abundance and kinematic measurements will help to better constrain the nature of the nebular knots.

\section{\bf Discussion and Summary} \label{sec:discussions}  

We have developed a mixture-model framework to assess the SN
explosion center of an SNR and quantify its positional uncertainty. We
applied this framework to the Balmer-dominated shell of the 
\snr{0548} in the LMC. The GMM fitting  \citep{McLachlan2000} performs an unsupervised machine-learning-based decomposition of the H$\alpha$ surface-brightness profiles along 18 position angles. We identified the
Balmer-dominated shock fronts and derived a revised explosion center at
R.A. $=5{:}47{:}48.5097$ and decl. $=-70{:}24{:}53.604$ (J2000), with
a positional uncertainty of $\sigma_{\rm cen}=5\farcs30$.

Using this revised explosion center and its quantified uncertainty, we
defined primary MS-companion and secondary helium-star search regions
for the 68.27\%, 95.45\%, and 99.73\% enclosed-probability levels. 
Because \snr{0548}
is relatively old, its search regions contain a large number of
candidate stars. Examining all three probability levels allows us to
progressively assess how the candidate stars change as the
enclosed-probability region is expanded.

Within the primary search region defined at the 99.73\%
enclosed-probability level, we identify four groups of
surviving-companion candidates: three MS candidates, Stars 98, 245,
and 368; four RG/TP-AGB candidates, Stars 25, 120, 136, and 380; three
stars that lie well above the red clump, Stars 9, 218, and 370; and a
number of stars near the post-He-flash RG models or the edge of the RG
branch.

Across the three enclosed-probability levels, we do not identify
a convincing MS surviving-companion candidate. Star 98, the only MS
candidate within the primary search region at the 68.27\%
enclosed-probability level, corresponds to an evolutionary age
much younger than that of \snr{0548}. Star 245 enters the primary search region at the 95.45\% enclosed-probability level
but does not closely match the expected present-day locations of the
post-impact MS models. Star 368 enters the primary search region at the 95.45\% level and lies close to its outer boundary.
Its location in the CMD is consistent with one
MS model at an evolutionary age of several thousand years.
However, it also overlaps with younger evolutionary phases
of other MS models. Its relatively large distance from the
revised explosion center makes it a less favored candidate. Nevertheless,
an MS surviving companion cannot be fully excluded. The absence of a
convincing MS candidate may point to SD systems with a low-mass companion,
a small binary separation, or a non-standard SD model \citep{Pan2014, Rau2022}.

In contrast, the RG, TP-AGB, and post-He-flash RG candidates show better
agreement with the symbiotic-channel models of \citet{Wang2025}. The nature
of the stars lying above the red clump remains uncertain. They may be surviving
companions with unusual photometric properties, foreground stars, unresolved
binaries, or normal evolved stars in the LMC. Nevertheless, the absence of a
convincing MS candidate, together with the presence of several evolved-star
candidates, including stars consistent with the RG, TP-AGB, and post-He-flash
RG models, is compatible with the symbiotic-channel scenario for the progenitor system of
\snr{0548}.

The detected ionized CSM mass has an estimated upper limit of 
approximately $0.18$--$0.38\,M_\odot$, assuming a volume filling
factor of unity. Because dense ionized material
may recombine on timescales shorter than the age of \snr{0548}, and
because faint or diffuse material may not be fully detected, the true
CSM mass could be higher. 
The presence of this dense CSM suggests mass loss before the SN explosion. 

From photometry alone, it remains challenging to determine whether any
of the identified stars is the surviving companion of the SN progenitor.
A more complete investigation of all candidate stars discussed above, including detailed comparisons with the different evolutionary phases and post-explosion times in the models of Wang et al. (2025), their Gaia properties, and possible interpretations, will be presented in a separate study. Future spectroscopic observations are also
needed to further test these candidates. Measurements of radial velocities,
stellar rotation, atmospheric parameters, and possible chemical anomalies
could help distinguish a surviving companion from the underlying stellar
population. In particular, spectroscopic follow-up of the RG, TP-AGB, and
post-He-flash RG candidates would provide an important test of the
symbiotic-channel interpretation.






\acknowledgments
This research is supported by the NSTC grant 114-2112-M-004-001-MY2 from the National Science and Technology Council of Taiwan. KCP is supported by the NSTC through grant NSTC 115-2112-M-007-003.

Machine learning tools were used to suggest language improvements within the manuscript.

We acknowledge the use of NASA’s Astrophysics Data System Bibliographic Services and the SIMBAD database, operated at CDS, Strasbourg, France \citep{Wenger2000}. 

This research is based on observations made with the NASA/ESA Hubble Space Telescope obtained from the Space Telescope Science Institute, which is operated by the Association of Universities for Research in Astronomy, Inc., under NASA contract NAS 5--26555. These observations are associated with program 13282.

The data described here may be obtained from the MAST archive at
\dataset[doi:10.17909/mmpk-jj66]{https://doi.org/10.17909/mmpk-jj66}.

\emph{Software:} SAOImage DS9 \citep{Joye2003}, astropy \citep{Astropy2018}, matplotlib \citep{Hunter2007}, numpy \citep{vanderWalt2011, Harris2020}, scipy \citep{Virtanen2020}, scikit-learn \citep{Pedregosa2011}


\end{CJK}

\bibliographystyle{apj}
\bibliography{cjli_20251217}
\end{document}